\documentclass[aps,pra,reprint,superscriptaddress,nofootinbib,amsmath,amssymb,table]{revtex4-2}
\usepackage[english]{babel}
\usepackage[margin=0.8in]{geometry}
\usepackage{graphicx}
\usepackage{booktabs,tabularx,tabularray,makecell,adjustbox}
\makeatletter
\IfPackageAtLeastTF{array}{2024/06/01}{%
    \def\switch@array{\let\@array@sw\@array@sw@LaTeX}%
}{}
\makeatother
\usepackage{float,placeins}
\usepackage{pifont}
\usepackage{tikz}
\usetikzlibrary{arrows.meta}
\usepackage[hidelinks]{hyperref}
\hypersetup{
    pdftitle={Atom-Wise Capacity Scaling Shifts the Accuracy–Cost Frontier for Machine Learning Force Fields},
    pdfauthor={Joshua Futterer, Johannes Maeß, J. Thorben Frank, Klaus-Robert Müller, Wolfgang Wenzel, Stefan Chmiela}
}
\input{architecture_names.tex}
\newcommand{\cmark}{\ding{51}}
\newcommand{\xmark}{\ding{55}}
\renewcommand{\arraystretch}{1.1}

\begin{document}

\title{Atom-Wise Capacity Scaling Shifts the Accuracy--Cost Frontier\texorpdfstring{\\}{} for Machine Learning Force Fields}

\author{Joshua Futterer}
\affiliation{BIFOLD, Berlin, Germany.}
\affiliation{Machine Learning Group, TU Berlin, Berlin, Germany.}
\affiliation{Institute of Nanotechnology, Karlsruhe Institute of Technology}
\author{Johannes Maeß}
\affiliation{BIFOLD, Berlin, Germany.}
\affiliation{Machine Learning Group, TU Berlin, Berlin, Germany.}
\author{J. Thorben Frank}
\affiliation{BIFOLD, Berlin, Germany.}
\affiliation{Machine Learning Group, TU Berlin, Berlin, Germany.}
\author{Klaus-Robert Müller\textsuperscript{*}}
\affiliation{BIFOLD, Berlin, Germany.}
\affiliation{Machine Learning Group, TU Berlin, Berlin, Germany.}
\affiliation{Department of Artificial Intelligence, Korea University, Seoul, South Korea.}
\affiliation{MPI for Informatics, Saarbr\"ucken, Germany.}
\author{Wolfgang Wenzel\textsuperscript{*}}
\affiliation{Institute of Nanotechnology, Karlsruhe Institute of Technology}
\author{Stefan Chmiela\textsuperscript{*}}
\affiliation{BIFOLD, Berlin, Germany.}
\affiliation{Machine Learning Group, TU Berlin, Berlin, Germany.}
{\renewcommand{\thefootnote}{*}%
\footnotetext{Corresponding authors: klaus-robert.mueller@tu-berlin.de, wolfgang.wenzel@kit.edu, stefan.chmiela@tu-berlin.de}}

\begin{abstract}
Machine learning force fields (MLFFs) are evolving from system-specific to broadly transferable, general-purpose models for molecular dynamics simulations. Learning from increasingly diverse chemical environments requires greater model capacity. The resulting increase in inference cost, however, limits the system sizes and simulation times accessible to molecular dynamics.
We address the architectural origin of this trade-off and reconsider how model capacity is allocated within equivariant architectures.
Our analysis identifies atom-wise transformations as a particularly effective target for scaling, leading us to develop the tensor-attention stack (TAS) as a general mechanism for efficiently increasing the representational capacity of equivariant architectures.
Across four representative state-of-the-art MLFFs, TAS substantially shifts the accuracy–cost frontier, enabling 2--10 times faster force evaluations than conventional message-width scaling at equal or better accuracy.
These gains extend beyond the molecular environments encountered during training and translate into improved predictions of vibrational frequencies and intermolecular interaction energies. Models incorporating TAS further reproduce emergent condensed-phase properties and enable nanosecond-scale simulations of water transport in an aquaporin membrane system.
\end{abstract}
\maketitle

\section{Introduction}

Machine learning force fields (MLFFs)~\cite{unke2021machine} have rapidly evolved from accurate predictors of individual molecular systems into broadly applicable general-purpose models trained on millions of quantum-mechanical structures~\cite{chen2022universal,deng2023chgnet,park2024scalable,yang2024mattersim,neumann2024orb,Kabylda2025, Kovcs2025,batatia2025foundation,PET-MAD-2025,barros2026open,wood2026family}.
The long-term goal of this development is to provide a single, computationally efficient model capable of driving molecular dynamics (MD) simulations with quantum-mechanical accuracy across diverse states of matter, thermodynamic conditions, and interaction regimes, without retraining for each new system~\cite{behler2026strategic}.
Progress in this direction relies heavily on expanding reference datasets to cover an increasingly broad range of chemical environments~\cite{wood2026family}, spanning diverse molecular spaces~\cite{smith2020ani, hoja2021qm7, ganscha2025qcml, levine2025open}, drug-like and biomolecular systems~\cite{eastman2023spice}, condensed-phase systems~\cite{kabylda2026qcell}, reactions and transition states~\cite{schreiner2022transition1x}, and materials and interfaces~\cite{chanussot2021open}.
However, realizing the benefits of data scaling requires greater model capacity, typically at the cost of increased inference time. This introduces a fundamental tension in molecular simulation: gains in accuracy and transferability come at the expense of accessible system sizes and simulation times.
This trade-off is reflected in the common practice of offering general-purpose MLFFs in multiple model sizes (e.g., -M, -L, and -XL variants)~\cite{Kovcs2025, wood2026family, lysogorskiy2026grace, bigi2026pushing}, each targeting a different balance between predictive accuracy and computational cost.

Existing efforts have largely focused on improving the efficiency and applicability of established architectures.
Recent work has explored introducing learned residual corrections~\cite{Kabylda2025, kabylda2026so3lr} and optimizing training dataset composition~\cite{kabylda2026qcell, dick2026penne} to extend the applicability of existing MLFFs. Specialized GPU kernels and operation fusion have improved their computational efficiency~\cite{bharadwaj2025efficient, tan2026high}. Other approaches seek to make more efficient use of model capacity through mixture-of-experts architectures~\cite{nascimento2026mixture, wood2026family, liu2026scaling} and knowledge distillation~\cite{matin2025teacher, oh2026lightweight}. Architectural simplifications offer further efficiency gains by relaxing physical constraints such as rotational equivariance and energy conservation~\cite{rhodes2025orb, PET-MAD-2025, eissler2026simple}. However, these constraints provide important inductive biases for accuracy, transferability, and simulation stability~\cite{bigi2024dark}. Despite these advances, the architectural origin of the capacity–cost trade-off remains largely unaddressed.

In this work, we reconsider how representational capacity is scaled in equivariant MLFFs.
This is primarily achieved by widening the features exchanged between atoms during message passing, incurring additional computational costs for every interacting pair~\cite{Kovcs2025, wood2026family, levine2025open, kabylda2026so3lr, ngo2026scaling, pengmei2025pushing, charkin2025atomic}. %
In contrast, transformations of the aggregated features are evaluated only once per atom, irrespective of the number of neighbors. This makes atom-wise operations a computationally attractive target for architectural scaling. Indeed, a gradual shift towards increasingly expressive atomic updates can already be observed in the development of equivariant architectures~\cite{anderson2019cormorant,simeon2023tensornet,batatia2022mace,bochkarev2024grace,lysogorskiy2026grace,thomas2018tensor,jing2021learning,schutt2021painn,batzner2022nequip,liao2023equiformer,fuchs2020se3,liao2024equiformerv2,liao2026equiformerv3, zhang2026node} (see Supplementary Sec.~\ref{sec:refinement_comparison}).
Here, we take this principle further by making atom-wise feature processing an independently scalable component.
To this end, we introduce the tensor-attention stack (TAS), which increases the expressivity of atomic updates through richer interactions among the aggregated features.
TAS is not specific to a particular MLFF model, as we demonstrate across four representative state-of-the-art architectures: \arch{eSEN}~\cite{fu2025learning}, \arch{ViSNet}~\cite{visnet}, \arch{MACE}~\cite{batatia2022mace}, and a variant of \sokrates~\cite{Frank2024}. Remarkably, increasing model capacity through TAS rather than widening the exchanged messages yields 2--10-fold faster force evaluation at equal or better force accuracy across all four models (Fig.~\ref{fig:dynamic_scaling}b).
We also assess whether the gains from TAS extend to substantially larger, unseen molecular environments, a defining requirement of general-purpose MLFFs.
Even on fragments of solvated crambin well beyond the size range covered by the training data, TAS yields a more favorable accuracy–cost trade-off (Fig.~\ref{fig:dynamic_scaling}c).
Moving beyond force accuracy, we further probe transferability at the level of emergent physical phenomena by evaluating the ability of an MLFF equipped with TAS to reproduce condensed-phase properties and describe water transport through a membrane protein. Taken together, our results establish a more efficient architectural scaling principle for MLFFs, opening new avenues for exploring complex molecular systems with quantum-mechanical accuracy.

\section{Results}

\begin{figure*}
    \centering
    \ifdefined\pdfinclusioncopyfonts\pdfinclusioncopyfonts=1\relax\fi
    \includegraphics[width=\linewidth,height=.807\textheight,keepaspectratio]{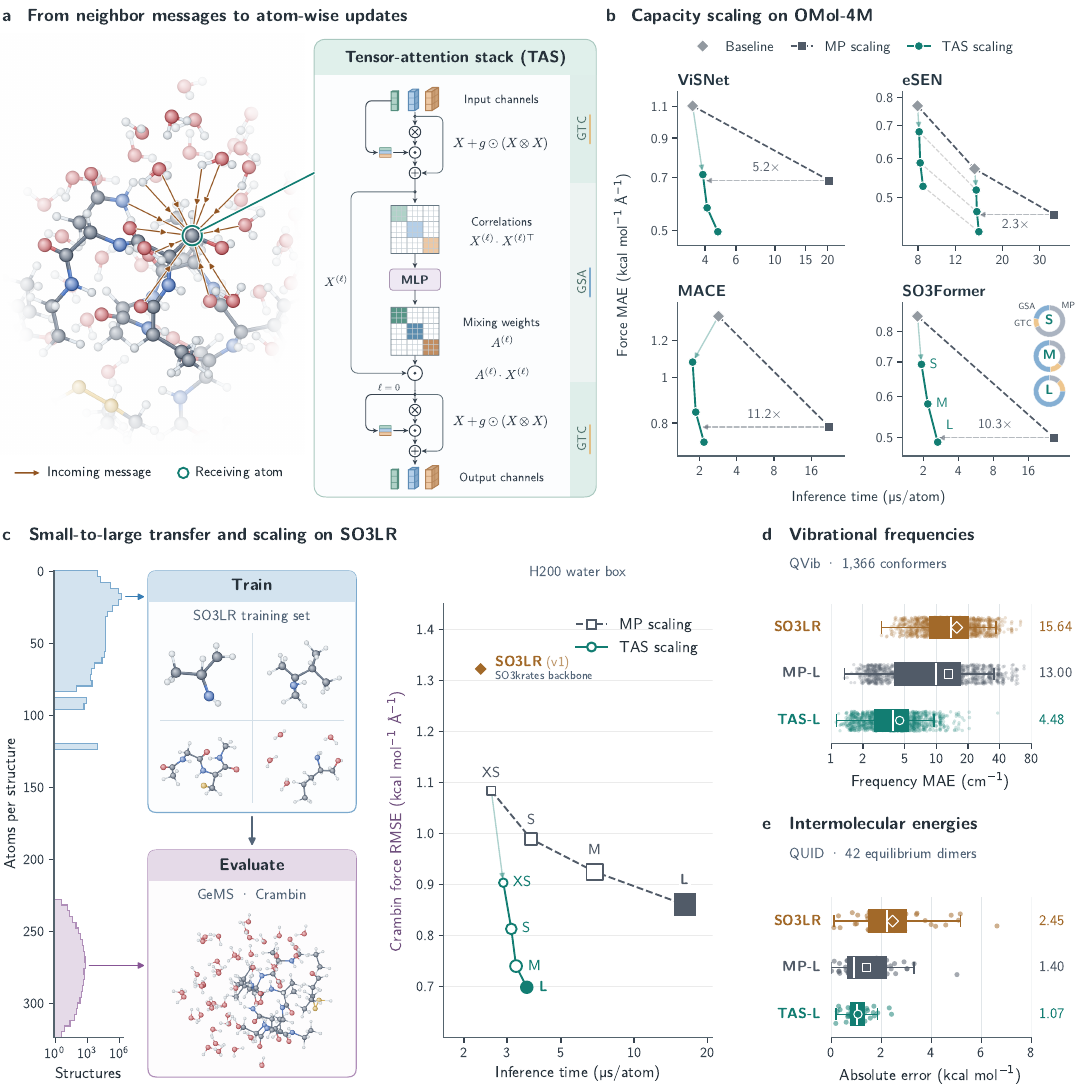}
    \caption{\textbf{TAS enables efficient scaling of equivariant force fields.}
        \textbf{a}, Each neighbor sends a message (brown arrow) to the receiving atom (green circle). After aggregation, the tensor-attention stack (TAS) updates the features once per atom. Two gated tensor couplings (GTC) flank geometric self-attention (GSA). The schematic omits linear projections and channel mixing within GTC for clarity.
        \textbf{b}, OMol-4M validation force MAE versus energy and force inference time. MP scaling increases message width. Horizontal arrows show interpolated speedups at matched MAE. Faint dashed lines connect equal TAS sizes across \arch{eSEN} widths. Rings show the fractions of \soformer{} parameters in GSA (blue), GTC (orange) and the message-passing backbone (MP, gray).
        \textbf{c}, Left, structure sizes in the \arch{SO3LR} training set (blue) and the 5,624 GeMS test fragments from solvated crambin (purple)~\cite{unke2024gems}. Right, crambin force-component RMSE after 40 epochs versus inference time on bulk water (NVIDIA H200). Squares show message-passing (MP) scaling with static mixing and circles show TAS scaling at fixed message width. XS, S, M and L denote increasing model size within each series.
        \textbf{d}, Vibrational frequency MAE per QVib conformer and \textbf{e}, absolute intermolecular interaction energy error per equilibrium QUID dimer relative to PBE0+MBD. Both benchmarks compare the original \arch{SO3LR} model (\sokrates) with the largest model in each series, indicated by filled markers in \textbf{c}. Dots show individual errors, boxes span the interquartile range and white lines mark medians. Symbols and numbers denote means.}
    \label{fig:dynamic_scaling}
\end{figure*}

Equivariant message-passing layers in MLFFs update the latent representation $X_i$ of each atom $i$ by aggregating messages from its neighbors $j \in \mathcal{N}(i)$, conditioned on their relative positions $\mathbf{r}_j-\mathbf{r}_i$,
\begin{equation}
    \begin{aligned}
        \mathcal M_i &= \sum_{j \in \mathcal{N}(i)}
        \phi(X_i, X_j, \mathbf{r}_j-\mathbf{r}_i), \\
        X_i' &= \psi(X_i, \mathcal M_i).
    \end{aligned}
    \label{eq:message_passing}
\end{equation}
The atomic representation $X_i=\{X_i^{(\ell)}\}_{\ell=0}^{\ell_{\max}}$ comprises feature matrices $X_i^{(\ell)} \in \mathbb{R}^{F_\ell \times (2\ell+1)}$ with $F_\ell$ channels at angular degree $\ell$.
Message computation and atom-wise feature updates are parameterized by equivariant functions $\phi$ and $\psi$, respectively.

Many contemporary architectures perform substantial feature
processing within $\phi$~\cite{thomas2018tensor,fuchs2020se3,batzner2022nequip,liao2023equiformer,liao2024equiformerv2}, combining two conceptually
distinct tasks: (1) encoding the local atomic
geometry~\cite{nigam2026reconstructing} and (2) transforming
the resulting latent representations to capture the complex
relationships that govern molecular energetics.
While the former inherently requires interatomic communication, much of the latter can be performed more efficiently through $\psi$, once per atom rather than per interacting pair~\cite{drautz2019atomic,schutt2021painn,zhang2026node}.
This motivates an alternative to conventional message-width scaling: keeping pairwise operations comparatively simple while concentrating architectural complexity in atom-wise transformations.

A powerful means of increasing the expressivity of atom-wise transformations is invariant conditioning, which allows unconstrained neural networks to parameterize equivariant transformations~\cite{thomas2018tensor,jing2021learning,schutt2021painn,batzner2022nequip,liao2023equiformer,fuchs2020se3}. We employ this principle to construct environment-dependent mixing matrices from rotationally invariant correlations between features, computed as inner products within each angular degree,
\begin{equation}
    I_i^{(\ell)} = X_i^{(\ell)} X_i^{(\ell)\top}.
    \label{eq:channel_correlations}
\end{equation}
A shared multilayer perceptron (MLP) $f$ jointly processes
these correlations across all angular degrees to generate the channel-mixing matrices, %
\begin{equation}
    \begin{aligned}
        \{A_i^{(\ell)}\}_{\ell}
        &= f\left(\{I_i^{(\ell)}\}_{\ell}\right), \\
        X_i^{\prime(\ell)}
        &= A_i^{(\ell)} X_i^{(\ell)}.
    \end{aligned}
    \label{eq:geometric_self_attention}
\end{equation}
Methods Sec.~\ref{sec:dynamic_interaction} and Supplementary Sec.~\ref{sec:tas_classification} describe the efficient implementation of both steps.
Unlike fixed or channel-norm-conditioned transformations used in prior work (see Supplementary Sec.~\ref{sec:refinement_comparison}), this operation accounts for the geometric relationships among features. We refer to it as geometric self-attention (GSA).

While GSA adaptively combines existing feature channels within their linear span at each angular degree, tensor products extend this feature space by constructing higher-order geometric features~\cite{anderson2019cormorant,simeon2023tensornet,batatia2022mace,bochkarev2024grace,lysogorskiy2026grace}. To this end, we employ gated tensor couplings (GTCs), which modulate the resulting equivariant features through learned scalar gates~\cite{schutt2021painn}.
In the tensor-attention stack (TAS), we place GSA between two GTCs (Fig.~\ref{fig:dynamic_scaling}a), allowing the second coupling to act on an environment-dependent combination of the features constructed by the first.
This composition gives the atom-wise update $\psi$ access to higher-order invariants and covariants without explicitly constructing full higher-order tensor products (Methods, Sec.~\ref{sec:dynamic_interaction}). The complementarity between these operations is also reflected in our ablation study, where the combination of GTC and GSA achieves the most favorable trade-off between predictive accuracy, computational cost and parameter count among the configurations tested (Supplementary Sec.~\ref{sec:tas_ablation}, Fig.~\ref{fig:omol_nodewise_blocks}).
All three operations are performed once per atom after message aggregation. Both the internal width of the GTCs and the capacity of the network $f$ generating the mixing matrices can be increased independently of feature width.
TAS thus enables model capacity to grow at fixed message widths, avoiding the increase of computational cost per interacting pair.

\subsection{Scaling atom-wise interactions with the tensor-attention stack}

To establish the generality of atom-wise scaling, we incorporate TAS into four architectures that differ in how they process geometric information.
\arch{MACE}~\cite{batatia2022mace} combines tensor-product convolutions with higher-order correlations constructed at each atom, whereas \arch{eSEN}~\cite{fu2025learning} employs $\mathrm{SO}(2)$ convolutions in bond-aligned coordinate frames~\cite{passaro2023reducing}.
\arch{ViSNet}~\cite{visnet} maintains learned edge representations across layers, updating them alongside the atomic features.
Finally, we introduce \soformer, which extends the lightweight, first-order message passing of \sokrates~\cite{Frank2024} to multiple equivariant channels per angular degree, enabling TAS to exploit correlations between them (Methods, Sec.~\ref{sec:message_passing}).

We train all models on OMol-4M, the four-million-structure training subset of Open Molecules 2025 (OMol25)~\cite{levine2025open}, which spans biomolecules, electrolytes, metal complexes and neutral organic molecules.
The OMol25 reference energies and forces were computed at the $\omega$B97M-V/def2-TZVPD level of theory~\cite{mardirossian2016wb97mv,weigend2005balanced,rappoport2010property}.
For each architecture, we compare two ways of increasing model capacity: widening the features propagated between atoms or replacing the native atom-wise update by TAS and progressively increasing its internal capacity at fixed message width (Supplementary Tables~\ref{tab:omol_scaling_esen}--\ref{tab:omol_scaling_so3former}).

Across all four architectures, increasing TAS capacity from S to L reduces the validation force MAE by 18--33\% at fixed message width (Fig.~\ref{fig:dynamic_scaling}b). The largest TAS variant for each architecture achieves a lower force error than the widest model with the native update while evaluating forces 2--10 times faster. Interpolating along each TAS series to match the force MAE of the widest model gives speedups of 2.3 for \arch{eSEN}, 5.2 for \arch{ViSNet}, 11.2 for \arch{MACE} and 10.3 for \soformer. Relative to the respective baselines, the largest TAS variants increase peak GPU memory use by 2--23\%, whereas the wider models require 2.0--7.4 times the baseline memory (Supplementary Fig.~\ref{fig:tas_cost}).
Atom-wise scaling and message-width scaling are complementary. For \arch{eSEN}, increasing TAS capacity improves accuracy at both message widths, while the wider backbone achieves lower force errors at every TAS size (Fig.~\ref{fig:dynamic_scaling}b).

Among the configurations tested, \soformer{} with TAS offers the most favorable accuracy--cost trade-off (Supplementary Fig.~\ref{fig:tas_only}). Even with TAS-S, \soformer{} achieves a lower force MAE than \arch{MACE} with TAS-L at a lower inference cost. At the largest TAS size, \soformer{} achieves a lower force MAE than \arch{ViSNet} while evaluating forces 1.8 times faster.
In the following, we explore how the combination of lightweight message passing and expressive atom-wise interactions in \soformer{} translates into improved accuracy and computational efficiency in molecular simulations.

\subsection{Scaling model capacity for molecular simulation}

Quantum reference forces for pretraining are most readily obtained for small molecular fragments. In a biomolecular simulation, the model must use what it learned from those fragments to predict forces in a much larger condensed-phase system (see also Ref.~\cite{unke2024gems}). We therefore assess the benefit of increasing model capacity by asking how accurately the interactions learned from small structures carry over to these larger systems at a given force-evaluation cost (Fig.~\ref{fig:dynamic_scaling}c).

We investigate this question within the \arch{SO3LR} framework~\cite{Kabylda2025}, which combines the \sokrates~\cite{Frank2024} backbone with short-range repulsion, long-range electrostatics and dispersion interactions. We replace only the neural backbone with \soformer and train all variants on the original \arch{SO3LR} dataset, computed at the PBE0+MBD level of theory~\cite{adamo1999pbe0,tkatchenko2012mbd}. Starting from a baseline with static channel mixing, we compare two routes to greater capacity. In the first, we widen the feature channels propagated between atoms while retaining static mixing. In the second, we scale the atom-wise capacity by introducing TAS at the baseline message width and increasing its internal widths for tensor-product coupling and for generating the channel-mixing matrices. %
To measure transfer, we evaluate each model on the GeMS top-down fragments extracted from solvated crambin~\cite{unke2024gems}. The \arch{SO3LR} training structures, which include GeMS bottom-up fragments, have a median size of 18 atoms. The 5,624 crambin fragments have a median size of 274 atoms and capture environments sampled from the solvated protein at a size accessible to quantum reference calculations (Fig.~\ref{fig:dynamic_scaling}c). We compare the root-mean-square error (RMSE) in force components on these fragments with the time per force evaluation on bulk water, expressed in $\mu\mathrm{s}$ per atom.

Increasing message width improves force accuracy on the crambin fragments at a substantial increase in inference cost (Fig.~\ref{fig:dynamic_scaling}c). At fixed message width, even the smallest TAS variant reduces the force RMSE from 1.084 to $0.904\,\mathrm{kcal\,mol^{-1}}\,\text{\AA}^{-1}$ relative to the static baseline, with a 12\% increase in inference time.
TAS-S (1.43M parameters) outperforms MP-L (0.813 versus $0.860\,\mathrm{kcal\,mol^{-1}}\,\text{\AA}^{-1}$) in 19\% of its inference time. TAS-L reaches a force RMSE of $0.699\,\mathrm{kcal\,mol^{-1}}\,\text{\AA}^{-1}$.

To test whether the benefits of TAS extend beyond force accuracy, we compare the largest models in the two scaling series, MP-L (29.4M parameters) and TAS-L (3.55M parameters). Following \arch{SO3LR}~\cite{Kabylda2025}, both models were trained on forces, molecular dipole moments, and Hirshfeld ratios, without directly fitting energies or Hessians. While forces probe the local gradient of the potential energy surface, harmonic vibrational frequencies probe its curvature near molecular minima, and intermolecular interaction energies measure the energy difference between associated and separated molecules. For both benchmarks, we compare predictions with published PBE0+MBD reference data, matching the level of theory used for \arch{SO3LR} training (Supplementary Sec.~\ref{sec:si:molecular}).
This allows us to assess how faithfully each architecture reproduces the underlying potential energy surface without conflating model errors with discrepancies between levels of theory or between theory and experiment.
We first evaluate harmonic vibrational frequencies on QVib~\cite{suarezdou2026qvib}, which comprises 1,366 conformers of 293 organic molecules. These frequencies determine the vibrational contributions to thermodynamic properties such as the entropy and heat capacity in the harmonic approximation. Across conformers, TAS scaling reduces the mean absolute error (MAE) in vibrational frequencies from 13.00 to 4.48\,cm$^{-1}$ compared with MP scaling, a reduction of 66\% (Fig.~\ref{fig:dynamic_scaling}d).
We further assess intermolecular interaction energies on QUID~\cite{puleva2025quid}, a benchmark of non-covalent interactions representative of protein--ligand binding motifs. Across its 42 equilibrium complexes, TAS scaling reduces the interaction energy MAE from 1.40 to $1.07\,\mathrm{kcal\,mol^{-1}}$, a reduction of 24\% (Fig.~\ref{fig:dynamic_scaling}e). Together, these results show that the benefits of TAS extend from force prediction to both relative energies and local curvatures of the potential energy surface.

\subsection{Accuracy and inference cost at larger model scale}\label{sec:omol_large}

\begin{figure*}
    \centering
    \includegraphics[width=\linewidth]{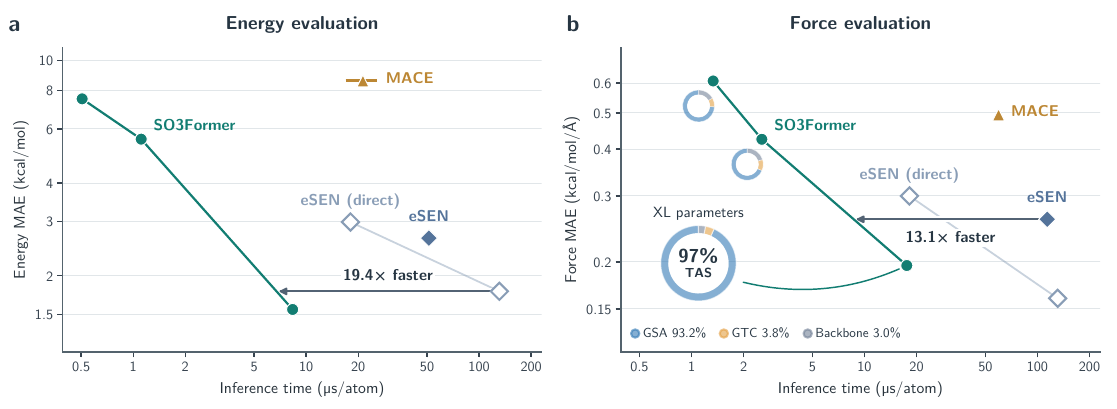}
    \caption{\textbf{Energy and force accuracy versus inference time on OMol-4M.}
    \textbf{a}, Energy MAE per structure versus energy-only inference time.
    \textbf{b}, MAE per Cartesian force component versus inference time for energies and forces together. Arrows show estimated speedups at matched MAE relative to \arch{eSEN}-md-d (\textbf{a}) and \arch{eSEN}-sm-cons (\textbf{b}), using log--log interpolation along the \soformer curve. From left to right, the green circles represent \soformer-S, -M and -XL. The rings in \textbf{b} show the fractions of parameters in GSA, GTC and the remaining backbone; percentages refer to \soformer-XL. Open diamonds denote direct-force models. For the direct-force \arch{eSEN} models, we retain the 30-neighbor limit specified by the released checkpoints. For all other models, we include all neighbors within the cutoff.}
    \label{fig:omol4m}
\end{figure*}

We next use OMol-4M to assess how the TAS-augmented \soformer compares with other force fields as its overall capacity increases. To scale up the full architecture, we increase the number of layers and widen both the propagated features and the internal dimensions of TAS. Of the 52 million parameters in \soformer-XL, 93.2\% are allocated to GSA, 3.8\% to GTC and 3.0\% to the remaining backbone (Fig.~\ref{fig:omol4m}b).
Both energy and force errors decrease as we scale from the 0.7-million-parameter \soformer-S through the 2.1-million-parameter \soformer-M to \soformer-XL (Fig.~\ref{fig:omol4m}). Energy evaluation takes 0.51, 1.11 and $8.35\,\mu\mathrm{s}$ per atom, respectively. Evaluating energies and forces together takes 1.33, 2.55 and $17.57\,\mu\mathrm{s}$ per atom. \soformer-XL achieves the lowest energy MAE in each of the four chemical categories (Table~\ref{tab:omol4m}).
With an energy MAE of 1.55~$\mathrm{kcal\,mol^{-1}}$ and a force-component MAE of 0.20~$\mathrm{kcal\,mol^{-1}}\,\text{\AA}^{-1}$, \soformer-XL improves on the energy-conservative \arch{eSEN}-sm-cons model in both metrics~\cite{levine2025open}. The similarly sized direct-force model \arch{eSEN}-md-d has a higher energy MAE but a lower force-component MAE of 0.16~$\mathrm{kcal\,mol^{-1}}\,\text{\AA}^{-1}$. Direct force prediction relaxes the constraint that forces must be the negative gradient of the predicted energy~\cite{bigi2024dark}.

To compare inference times at matched accuracy, we interpolate between \soformer-M and \soformer-XL. We use the respective model cutoffs and neighbor limits (Supplementary Sec.~\ref{sec:si:timing}). At the energy MAE of \arch{eSEN}-md-d ($1.78\,\mathrm{kcal\,mol^{-1}}$), we estimate a 19.4-fold speedup for energy evaluation (Fig.~\ref{fig:omol4m}a). At the force-component MAE of \arch{eSEN}-sm-cons ($0.26\,\mathrm{kcal\,mol^{-1}}\,\text{\AA}^{-1}$), we estimate a 13.1-fold speedup for force evaluation, including differentiation of the energy for both models (Fig.~\ref{fig:omol4m}b). At the force-component MAE of the direct-force model \arch{eSEN}-sm-d ($0.30\,\mathrm{kcal\,mol^{-1}}\,\text{\AA}^{-1}$), we estimate a threefold speedup for \soformer despite computing forces by differentiation and including all neighbors within the cutoff.

\begin{table*}
  \centering
  \small
  \caption{Results on the OMol-4M validation set, broken down by chemical category. Energy and force mean absolute errors (MAEs) are reported in $\mathrm{kcal\,mol^{-1}}$ and $\mathrm{kcal\,mol^{-1}}\,\text{\AA}^{-1}$, respectively. The conservative column indicates whether forces are computed as gradients of the predicted energy. Parentheses give the approximate number of trainable parameters in millions. The \arch{eSEN} MAEs ($\dagger$) are from Table~13 of Levine \textit{et al.}~\cite{levine2025open}. The \arch{MACE}-OMOL-0 XL benchmark~\cite{maceomol4m} ($\ddagger$) uses the full neutral-organics split in that column and a stratified 5\% validation sample in the other columns, excluding two neon-containing structures unsupported by the model. Bold marks the best, underlined the second-best, full-split result for each metric.} \label{tab:omol4m}
  \setlength{\tabcolsep}{2.8pt}
  \begin{adjustbox}{max width=\textwidth}
    \begin{tabular}{lccccccccccc}
\toprule
Model & Conservative & \multicolumn{2}{c}{Biomolecules} & \multicolumn{2}{c}{Electrolytes} & \multicolumn{2}{c}{Metal complexes} & \multicolumn{2}{c}{Neutral organics} & \multicolumn{2}{c}{Total} \\
\cmidrule{3-12}
& & Energy & Forces & Energy & Forces & Energy & Forces & Energy & Forces & Energy & Forces \\
\midrule
\rowcolor{gray!15}
\soformer-S (0.71M) & \cmark & 7.98 & 0.42 & 8.09 & 0.62 & 7.74 & 1.38 & 1.90 & 0.72 & 7.51 & 0.61 \\
\rowcolor{gray!15}
\soformer-M (2.1M) & \cmark & 6.55 & 0.28 & 5.86 & 0.43 & 5.23 & 1.07 & 1.26 & 0.47 & 5.56 & 0.43 \\
\rowcolor{gray!15}
\soformer-XL (52M) & \cmark & \textbf{1.40} & \underline{0.10} & \textbf{1.62} & \underline{0.19} & \textbf{2.72} & \underline{0.68} & \textbf{0.45} & \textbf{0.19} & \textbf{1.55} & \underline{0.20} \\
\arch{eSEN}-sm-d (6.3M)$^\dagger$ & \xmark & 2.94 & 0.19 & 3.11 & 0.29 & 4.45 & 0.93 & 1.38 & 0.47 & 2.99 & 0.30 \\
\arch{eSEN}-sm-cons (6.3M)$^\dagger$ & \cmark & 2.90 & 0.14 & 2.71 & 0.26 & 3.61 & 0.82 & 0.97 & 0.39 & 2.65 & 0.26 \\
\arch{eSEN}-md-d (51M)$^\dagger$ & \xmark & \underline{1.62} & \textbf{0.08} & \underline{1.81} & \textbf{0.15} & \underline{3.29} & \textbf{0.63} & \underline{0.77} & \underline{0.21} & \underline{1.78} & \textbf{0.16} \\
\arch{MACE-OMOL-0} XL (51M)$^\ddagger$ & \cmark & 8.72 & 0.18 & 8.28 & 0.56 & 8.98 & 1.14 & 1.19 & 0.30 & 8.59 & 0.49 \\
\bottomrule
\end{tabular}

  \end{adjustbox}
\end{table*}

\subsection{Predicting liquid properties}
\begin{figure*}
    \centering
    \includegraphics[width=\linewidth,height=0.80\textheight,keepaspectratio]{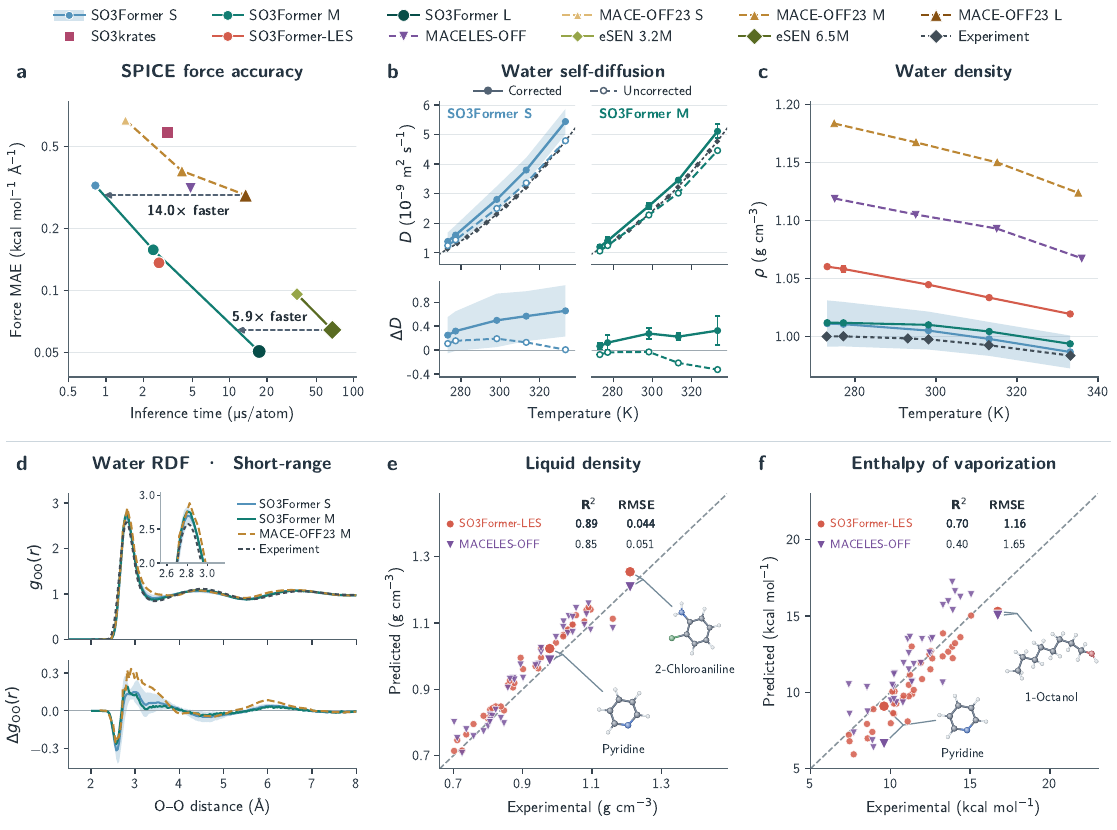}
    \caption{\textbf{Force prediction on SPICE and simulated liquid properties.}
    \textbf{a}, SPICE test force MAE versus energy and force inference time on bulk water.
    Arrows show speedups at matched MAE over \arch{MACE-OFF23} L and \arch{eSEN}-6.5M
    by log--log interpolation along the \soformer curve. We use published MAEs for
    \arch{MACE-OFF23}, \arch{eSEN} and \arch{MACELES-OFF}~\cite{Kovcs2025,fu2025learning,kim2025les}.
    We timed \arch{MACE-OFF23} with cuEquivariance
    and \arch{eSEN} on the corresponding architectures without the published weights.
    LES points pair full-model errors with fused cuEquivariance backbone
    timings excluding electrostatics (Supplementary Sec.~\ref{sec:si:timing}).
    \textbf{b}, Water self-diffusion coefficient $D$ for \soformer-S and -M before (open symbols) and after (filled symbols) the Yeh--Hummer finite-size correction~\cite{yeh2004diffusion}. Each fit uses the full 1~ns analysis window. Uncertainties are shown only for corrected values. The lower panels show $\Delta D=D_{\mathrm{model}}-D_{\mathrm{exp}}$ in the same units, with experimental data from Reddy \textit{et al.}~\cite{reddy2016mbpol} linearly interpolated to the simulation temperatures.
    \textbf{c}, Water density $\rho$ with experimental data from Kovács \textit{et al.}~\cite{Kovcs2025}. Error bars for \soformer-M in \textbf{b,c} and \soformer-LES in \textbf{c} show sample standard deviations across four 250~ps blocks. Densities for \arch{MACE-OFF23} M~\cite{Kovcs2025} and \arch{MACELES-OFF}~\cite{kim2025les} are from the literature.
    \textbf{d}, Oxygen--oxygen radial distribution functions of water for short-range models at 298.15~K and X-ray diffraction data at 295~K~\cite{skinner2013benchmark,skinner2014structure,reddy2016mbpol}. The inset enlarges the first peak. Below, $\Delta g_{\mathrm{OO}}(r)=g_{\mathrm{OO}}^{\mathrm{model}}(r)-g_{\mathrm{OO}}^{\mathrm{exp}}(r)$.
    For \soformer-S, the force MAE in \textbf{a} and water properties in \textbf{b--d} are means across five independently trained models. Shaded bands in \textbf{b--d} show one sample standard deviation across models.
    \textbf{e}, Density $\rho$ and \textbf{f}, enthalpy of vaporization $\Delta H_{\mathrm{vap}}$ for 39 molecular
    liquids. Gray lines link each illustrated molecule to both predictions.
    Dashed lines indicate perfect agreement.
    $R^2$ and RMSE are relative to experiment~\cite{kim2025les}; bold values indicate the higher $R^2$ and lower RMSE.
    }
    \label{fig:spice_results}
\end{figure*}

We next ask how well \soformer reproduces experimental properties of molecular liquids in MD simulations. We train on the charge-neutral SPICE~\cite{eastman2023spice} subset used for \arch{MACE-OFF}~\cite{Kovcs2025}. The SPICE reference energies and forces were computed at the $\omega$B97M-D3(BJ)/def2-TZVPPD level of theory~\cite{mardirossian2016wb97mv,najibi2018nonlocal,weigend2005balanced,rappoport2010property}. We evaluate the structure, density and self-diffusion of liquid water as well as the densities and enthalpies of vaporization of organic liquids.
On the SPICE test set, we compare the accuracy and computational efficiency of \soformer, \sokrates~\cite{Frank2024}, \arch{MACE-OFF23}~\cite{batatia2022mace,Kovcs2025}, and \arch{eSEN}~\cite{fu2025learning}, alongside the long-range variants \soformer-LES and \arch{MACELES-OFF}~\cite{kim2025les}. The \soformer variants offer a favorable speed--accuracy trade-off (Fig.~\ref{fig:spice_results}a). Supplementary Tables~\ref{tab:spice} and~\ref{tab:spice-rmse} report energy and force MAEs and RMSEs, respectively, by test subset.

Bulk water tests whether interactions learned from finite molecular configurations transfer to the condensed phase. Agreement with experiment depends on the accuracy of both the learned potential and the underlying electronic-structure approximation, as well as the neglect of nuclear quantum effects. To assess the sensitivity of the predictions to initialization, we trained five independent \soformer-S models.
Across the temperature range studied, all five \soformer-S models predicted water densities closer to experiment than the published \arch{MACE-OFF23} M and \arch{MACELES-OFF} curves (Fig.~\ref{fig:spice_results}c). At 298.15~K, the five predictions ranged from 0.990 to $1.029~\mathrm{g\,cm^{-3}}$. \soformer-LES predicted higher densities than the short-range \soformer-S and -M models, but lower densities than \arch{MACELES-OFF}. The short-range models also reproduced the experimental oxygen--oxygen radial distribution function more closely than \arch{MACE-OFF23} M (Fig.~\ref{fig:spice_results}d).
Both short-range models captured the increase in water self-diffusion with temperature (Fig.~\ref{fig:spice_results}b). At 298.15~K, the Yeh--Hummer correction for finite system size~\cite{yeh2004diffusion} increased the mean diffusion coefficient of \soformer-S from $2.50$ to $2.80$ and that of \soformer-M from $2.28$ to $2.58$, in units of $10^{-9}\,\mathrm{m^2\,s^{-1}}$. Both corrected estimates exceed the experimental value of $2.30$~\cite{reddy2016mbpol}. The close agreement of the uncorrected \soformer-M estimate illustrates how finite-size effects can mask a discrepancy with experiment.

To assess transfer beyond water, we compare densities and enthalpies of vaporization for 39 molecular liquids against the experimental compilation of Kim \textit{et al.}~\cite{kim2025les} (Fig.~\ref{fig:spice_results}e,f). \soformer-LES has lower RMSE than \arch{MACELES-OFF} for both properties: $0.044$ versus $0.051\,\mathrm{g\,cm^{-3}}$ for density and $1.16$ versus $1.65\,\mathrm{kcal\,mol^{-1}}$ for enthalpy of vaporization.
The individual density and vaporization enthalpy predictions are reported in Supplementary Table~\ref{tab:liquid_densities}.

\subsection{A large-scale study: Water transport through aquaporin-1}
\begin{figure*}
    \centering
    \includegraphics[width=\linewidth]{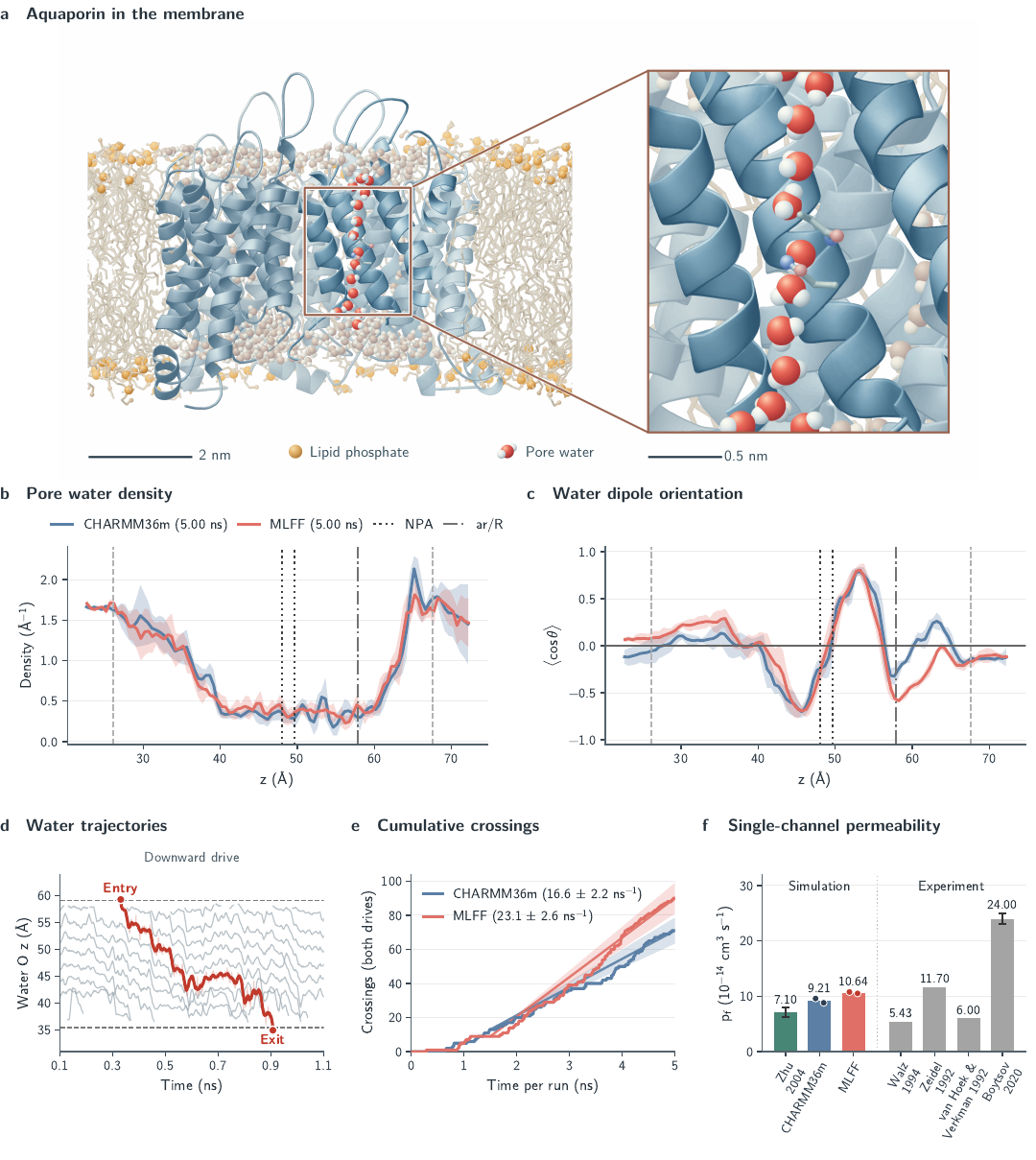}
    \caption{{\bf Pressure-driven water transport through aquaporin-1.}
    \textbf{a}, AQP1 in a POPE bilayer and a close-up of one pore. Bulk water is omitted.
    \textbf{b}, Water oxygens per unit length and \textbf{c}, mean dipole orientation relative to $+z$ under downward drive for \soformer-S (MLFF) and CHARMM36m.
    \textbf{d}, One complete water passage (red) and neighboring water oxygens (gray) in the downward-driven \soformer-S simulation. Dashed lines mark the passage boundaries.
    \textbf{e}, Complete passages summed over four pores and both drives at equal elapsed times. Lines and shading show rates from 1.5 to 5~ns and Poisson counting uncertainties.
    \textbf{f}, Single-channel osmotic water permeability $p_f$ from signed fluxes under opposite pressure gradients. Dots show estimates for each direction. Zhu et al. report a simulation value. Gray bars show experimental estimates. The error bar for Boytsov et al. gives the standard error of the fitted permeability. }
    \label{fig:aquaporin}
\end{figure*}

Aquaporin-1 (AQP1) allows water to cross cell membranes rapidly along osmotic gradients and supports water reabsorption in the proximal tubule of the kidney~\cite{sui2001aqp1,schnermann1998aqp1}.
Accurately simulating this process requires a faithful description of the structure and dynamics of liquid water. As water molecules enter the single-file region of the pore, they lose hydrogen bonds to neighboring water molecules and form new ones with residues lining the pore~\cite{wachlmayr2023entropic}. Simulations of AQP1 have shown that the predicted permeability is sensitive to the choice of water model~\cite{gonzalez2021influence}.
Classical water models are commonly parameterized to reproduce experimental bulk properties, such as the equilibrium density and enthalpy of vaporization~\cite{jorgensen1983tip3p,wang2013systematic}.
For MLFFs trained exclusively on quantum-chemical data, these properties must emerge from the learned intermolecular interactions alone. Reproducing them accurately remains challenging for general-purpose MLFFs.
All four OMol25-trained models tested by Batatia \textit{et al.}~\cite{batatia2026macepolar} overestimated water density near room temperature substantially, likely reflecting a bias in the $\omega$B97M-V reference data.
At 300~K, \arch{SO3LR} underestimates the self-diffusion coefficient of water~\cite{Kabylda2025}.
We therefore selected the SPICE-trained \soformer-S for the AQP1 simulations based on its agreement with experiment for both properties (Fig.~\ref{fig:spice_results}b,c).
We tested whether this description of bulk water transfers to pressure-driven transport through an AQP1 tetramer embedded in a solvated lipid bilayer (Fig.~\ref{fig:aquaporin}a). The simulated system contains 84,552 atoms, compared with a median of 32 and a maximum of 150 atoms in the training set, which contains neither complete proteins nor intact lipids. We examined both water orientation and transport within the pore under an applied pressure gradient, with positional restraints on the protein and lipids. Following the pressure-driving protocol of Zhu \textit{et al.}~\cite{zhu2004theory}, we ran 5~ns simulations with \soformer-S and the classical force field CHARMM36m for each direction of the applied pressure gradient.
The two force fields gave similar axial profiles of water oxygen density, from the low density in the pore interior to the steep rise at the extracellular entrance (Fig.~\ref{fig:aquaporin}b). Both also captured the reversal of the mean axial water dipole near the conserved asparagine--proline--alanine (NPA) motifs (Fig.~\ref{fig:aquaporin}c).
Figure~\ref{fig:aquaporin}d shows a complete passage of a water molecule through the pore.
Across all four pores and both 5~ns trajectories per force field, we observed 90 complete passages with \soformer-S and 71 with CHARMM36m (Fig.~\ref{fig:aquaporin}e).
We estimated the single-channel osmotic water permeability $p_f$ from the change in net water flux between opposing pressure gradients (Supplementary Sec.~\ref{sec:permeability-estimate}).
The single-channel permeability predicted by \soformer-S agreed closely with CHARMM36m and fell within the range of experimental estimates (Fig.~\ref{fig:aquaporin}f). In units of $10^{-14}\,\mathrm{cm^3\,s^{-1}}$, we obtained $10.6 \pm 1.3$ for \soformer-S and $9.2 \pm 3.9$ for CHARMM36m (mean $\pm$ standard deviation across the four pores). In the same units, reconstitution studies reported $5.43$~\cite{walz1994}, $6.0$~\cite{vanhoek1992} and $11.7$~\cite{zeidel1992}, while micropipette aspiration yielded $24 \pm 1$~\cite{boytsov2020}.
Outside the AQP1 pores, however, we observed a qualitative difference between the simulations. With \soformer-S, seven water molecules reached the bilayer midplane and three of them crossed the entire bilayer, which we did not observe with CHARMM36m. The increased water penetration observed with \soformer-S may reflect limited coverage of lipid headgroups in the SPICE dataset. An ensemble analysis reveals elevated force uncertainty at the lipid--water interface (Supplementary Sec.~\ref{sec:bilayer-entry}).

\section{Discussion \& Conclusion}

The development of general-purpose MLFFs requires architectures that can exploit increasingly diverse training data while retaining the computational efficiency necessary for large-scale MD simulations. To that end, we propose a new architectural scaling paradigm that concentrates model capacity in atom-wise transformations rather than interatomic message passing.
TAS realizes this principle through richer interactions among aggregated atomic features, offering a broadly applicable means of improving the accuracy–cost trade-off across a broad range of modern equivariant MLFFs.
Among the models tested, TAS-augmented \soformer{} achieved the most favorable accuracy--cost trade-off (Supplementary Fig.~\ref{fig:tas_only}). Its use of a light-weight message-passing based on first-order covariants suggests that more expressive atomic updates can reduce the need for complex pairwise operations.

The benefits of the proposed scaling strategy extend beyond improved accuracy on standard energy and force benchmarks. Our results show that these gains translate into more accurate predictions of physically relevant quantities across scales, from molecular vibrations and intermolecular interactions to emergent properties of condensed-phase systems.
In the aquaporin membrane system, which lies well outside the size range covered by the training data, we obtain water permeabilities within the range of experimental estimates (Fig.~\ref{fig:aquaporin}f).
The elevated force uncertainty near lipid headgroups further suggests that targeted additions to the training data could improve the reliability of simulations at biological interfaces.

These architectural advances complement efforts to improve computational efficiency through optimized implementations and hardware utilization.
TAS achieves these efficiency gains using standard dense matrix multiplications in FP32 arithmetic and existing libraries for equivariant tensor products~\cite{nvidia2026cuequivariance,bharadwaj2025efficient,lee2025flashtp,peltre2026e3j}, without introducing any new low-level computational primitives.
Within molecular simulation, our approach could furthermore be combined with recent methodological advances that reduce the computational cost per integration step, such as warm-started implicit MLFFs~\cite{maess2026implicit}, or the number of integration steps through learned finite-time propagators~\cite{thiemann2025forcefree,bigi2025flashmd,thompson2026atom,ripken2026learning}.
Our approach could also benefit other learning tasks that rely on equivariant message-passing architectures, such as generative modeling of molecules~\cite{frank2026sampling} and materials~\cite{zeni2025mattergen}.

Overall, our work addresses an architectural bottleneck that has limited the extent to which molecular simulation can benefit from the data-driven scaling that has been central to recent advances in machine learning. By enabling MLFFs to more effectively exploit the growing availability of quantum-mechanical training data, we advance the transition towards broadly transferable models that extend the reach of predictive molecular simulations across chemical, spatial and temporal scales.

\FloatBarrier
\section{Methods}
\label{sec:methods}

Following the graph neural network paradigm~\cite{gilmer_neural_2017}, \soformer alternates message passing between atoms with atom-wise refinement by the tensor-attention stack (TAS).
Both blocks use residual connections. We apply equivariant layer normalization to the input of each block and to its output before adding it to the residual stream. We omit these normalizations in the equations below.
Throughout, we use real spherical harmonics and the corresponding orthogonal irreducible representations of $\mathrm{SO}(3)$.
For atom $i$, we write $f_i=X_i^{(0)}$ for the invariant features and $x_i^{\ell mk}=[X_i^{(\ell)}]_{km}$ for the equivariant components at degrees $\ell=1,\ldots,\ell_{\max}$. Rows index channels $k=1,\ldots,F_\ell$ and columns index components $m=-\ell,\ldots,\ell$. We omit $k$ when referring to all channels at once.

\subsection{Tensor-attention stack}
\label{sec:dynamic_interaction}

TAS places geometric self-attention (GSA, Eqs.~\eqref{eq:channel_correlations} and~\eqref{eq:geometric_self_attention}) between two gated tensor couplings (GTCs, Fig.~\ref{fig:dynamic_scaling}a). All three stages act once per atom and layer.

\paragraph{Gated tensor coupling.}
Each GTC projects the features $X_i^{(\ell)}$ at every angular degree, including $X_i^{(0)}=f_i$, to a common width $D_{\mathrm{GTC}}$ via $Z_i^{(\ell)}=W_{\mathrm{in}}^{(\ell)}X_i^{(\ell)}$.
As in \arch{Cormorant}~\cite{anderson2019cormorant}, we couple the representation with itself through channel-wise Clebsch--Gordan products.
We mix the resulting quadratic covariants within each degree and apply a sigmoid gate derived from the projected scalar features~\cite{weiler2018steerable}.
For $\ell>0$, the residual update is
\begin{equation}
    \begin{aligned}
        T_i^{(\ell)} &= [Z_i\otimes_{\mathrm{sym}} Z_i]^{(\ell)},\\
        g_i &= \sigma(W_{\mathrm{gate}} Z_i^{(0)}),\\
        X_i^{\prime(\ell)} &= X_i^{(\ell)} + W_{\mathrm{out}}^{(\ell)}
        \bigl[g_i\odot (W_{\mathrm{mix}}^{(\ell)}T_i^{(\ell)})\bigr].
    \end{aligned}
    \label{eq:gtc_update}
\end{equation}
The symmetric tensor product $\otimes_{\mathrm{sym}}$ assigns a learned weight to each coupling path and channel. The gate for each channel is shared across all degrees and $m$ components. The output projection restores the input width.

\paragraph{Geometric self-attention.}
We now write $X_i^{(\ell)}\in\mathbb R^{F_\ell\times(2\ell+1)}$ for the features entering GSA, with one channel per row. The inner product of two rows measures their alignment and is unchanged by a common rotation. These inner products form the Gram matrix at each degree,
\begin{align}
    I_i^{(\ell)} &= X_i^{(\ell)}X_i^{(\ell)\top}, \nonumber\\
    [I_i^{(\ell)}]_{pq} &= \sum_{m=-\ell}^{\ell}[X_i^{(\ell)}]_{pm}[X_i^{(\ell)}]_{qm} .
    \label{eq:pairwise_contractions}
\end{align}
At $\ell=0$ this reduces to products of scalar channels. The generator $f$ in Eq.~\eqref{eq:geometric_self_attention} consists of a shared MLP and degree-specific output projections. The MLP produces a conditioning vector $h_i\in\mathbb R^{D_{\mathrm{GSA}}}$. For $\ell>0$, the dense form of the update is
\begin{align}
    h_i &= \mathrm{MLP}\bigl(\{I_i^{(\ell)}\}_\ell\bigr), \nonumber\\
    X_i^{\prime(\ell)} &= A_i^{(\ell)}X_i^{(\ell)},
    \qquad A_i^{(\ell)}=A^{(\ell)}(h_i) .
    \label{eq:dynamic_interaction_generator}
\end{align}
Correlations at one degree can thus change the mixing at another, even though each matrix acts only within its own degree. The operation is linear in the features for fixed $A_i^{(\ell)}$, but the matrix is recomputed from the features at each atom. Because the correlations are invariant and the same matrix is applied to every $m$ component, the update preserves equivariance.

Correlating the quadratic features of the first GTC gives GSA access to fourth-order invariants. After mixing, the second GTC can couple these features to form fourth-order covariants (Supplementary Sec.~\ref{sec:tas_classification}).

\paragraph{Low-rank parameterization.}
Full Gram matrices and dense mixing matrices each contain $F_\ell^2$ entries. We reduce this cost for large $F_\ell$ using independent learned projections $P^{(\ell)}$ and $Q^{(\ell)}$,
\begin{align}
    \widetilde I_i^{(\ell)}
    &= X_i^{(\ell)}\bigl(P^{(\ell)}X_i^{(\ell)}\bigr)^\top,\label{eq:low_rank_contractions}\\
    A_i^{(\ell)}
    &= M_i^{(\ell)}Q^{(\ell)},\qquad \ell>0.
    \label{eq:low_rank_dynamic_update}
\end{align}
The generator predicts $M_i^{(\ell)}$ from the projected correlations across all degrees. At fixed projection ranks, both the number of correlations and the number of predicted mixing coefficients grow linearly with $F_\ell$. For scalar channels, we use block-diagonal mixing. Further details on the parameterization of the correlation and mixing operators are provided in Supplementary Sec.~\ref{sec:tas_classification}.

\subsection{Message passing with first-order covariants}
\label{sec:message_passing}

\soformer leverages and generalizes the lightweight attention-based message passing of \sokrates~\cite{Frank2024} (Supplementary Sec.~\ref{sec:edge_messages}).
The original formulation uses one equivariant channel per angular degree $\ell>0$. In \soformer, each degree can carry multiple equivariant channels, allowing TAS to exploit correlations between channels of the same degree.
We use both the edge direction and the atomic features to construct first-order covariants for the equivariant messages and second-order invariants for the spherical filters. Weighting the covariants requires only scalar multiplication, and the invariants are obtained by inner products. We reserve Clebsch--Gordan tensor products for TAS, where they couple angular degrees after aggregation.
For each directed edge $j\rightarrow i$, we compute a single invariant message
\begin{equation}\label{eq:msg}
    u_{ij} = \phi_{\mathrm{cut}}(r_{ij})\,w_{ij}\odot k_j,
    \qquad k_j = W_K f_j,
\end{equation}
where $\phi_{\mathrm{cut}}$ is a smooth cutoff function and $W_K\in\mathbb R^{F_0\times F_0}$ is a learned projection of the sender's invariant features.
We aggregate $u_{ij}$ directly for the invariant update and reuse it to compute the attention coefficients for the equivariant update. This allows us to evaluate the edge filter only once for both updates.
Following \sokrates, we decompose the filter into radial and spherical contributions,
\begin{equation}
    w_{ij}=w_{ij}^{\mathrm{rad}}+w_{ij}^{\mathrm{sph}}.
\end{equation}

\paragraph{Radial filters.}
The radial filter follows the continuous-filter construction of \arch{SchNet}~\cite{schutt2017schnet}, in which the edge distance $r_{ij}=\|\mathbf r_j-\mathbf r_i\|_2$ is embedded using $N_{\mathrm{rad}}$ radial basis functions and subsequently passed through a multilayer perceptron,
\begin{align}\label{eq:w_rad}
    w_{ij}^{\mathrm{rad}}
    = \mathrm{MLP}_{[F_0,F_0]}(b_{ij}^1,\ldots,b_{ij}^{N_{\mathrm{rad}}}).
\end{align}
We use the basis introduced by \arch{PhysNet} \cite{Unke2019},
\begin{align}\label{eq:rad_basis}
    b_{ij}^n =
    \exp\left[-\gamma\left(\exp(-r_{ij})-\mu_n\right)^2\right],
\end{align}
where $\mu_n$ is the center of basis function $n$ and $\gamma$ is a precomputed constant determined by $r_\mathrm{cut}$ and $N_{\mathrm{rad}}$.
For molecular dynamics, we can tabulate the learned mapping $r_{ij}\mapsto w_{ij}^{\mathrm{rad}}$ after training and evaluate it by Hermite spline interpolation. This replaces both the radial basis expansion and the MLP in Eqs.~\eqref{eq:w_rad} and \eqref{eq:rad_basis}. We disabled this optimization in inference benchmarks for a fair comparison with other architectures that could benefit from similar optimizations.

\paragraph{Spherical filters.}
At each degree $\ell>0$, we apply learned channel projections $P_s^{(\ell)}$ and $P_t^{(\ell)}$ to the sender and receiver features and form the equivariant shift
\begin{equation}
    \Delta x_{ij}^{\ell m} = P_s^{(\ell)} x_j^{\ell m} - P_t^{(\ell)} x_i^{\ell m}.
\end{equation}
For each projected channel $k$, we compute two second-order invariants,
\begin{align}
    s_{ij}^{\ell k} &= \sum_m \bigl(\Delta x_{ij}^{\ell mk}\bigr)^2,\\
    p_{ij}^{\ell k} &= \sum_m \Delta x_{ij}^{\ell mk}Y^{\ell m}(\hat{\mathbf r}_{ij}).
\end{align}
The spherical filter in \sokrates depends only on squared shift norms. In addition to these norms, we use $p_{ij}^{\ell k}$ to capture the alignment of the shift with the spherical harmonics of the edge direction $\hat{\mathbf r}_{ij}=(\mathbf r_j-\mathbf r_i)/r_{ij}$. The spherical filter combines both sets of invariants across degrees and channels,
\begin{equation}\label{eq:sph_filter}
    w_{ij}^{\mathrm{sph}}
    = \mathrm{MLP}\left(\{s_{ij}^{\ell k}\},\{p_{ij}^{\ell k}\}\right).
\end{equation}

\paragraph{Invariant update.}
The messages $u_{ij}$ are aggregated to update the invariant features,
\begin{align}\label{eq:inv_update}
    \hat f_i
    = f_i
    + \mathrm{MLP}
    \left[\frac{1}{\sqrt{F_0}}\sum_{j\in\mathcal N(i)}u_{ij}\right]
    \odot q_i^0,
\end{align}
where the query is computed from the features of the receiving atom,
\begin{align}\label{eq:qinv}
    q_i^0
    = \mathrm{MLP}(f_i).
\end{align}
Unlike the query--key--value inner product used in \sokrates, the element-wise query operation is applied after aggregation and therefore remains an atom-wise operation.

\paragraph{Equivariant update.}
At each angular degree, \sokrates transmits a weighted edge harmonic. \soformer{} can additionally transmit the sender's equivariant features. We describe the general case with separate weights for the edge harmonics ($B=Y$) and sender features ($B=X$).
For each $\ell>0$, the branch messages $u_{ij}^{Y,\ell}$ and $u_{ij}^{X,\ell}$ are the first and second halves of $u_{ij}$, respectively.
A single MLP maps the receiving atom's invariant features to queries for all degrees and branches,
\[
    \{q_i^{Y,\ell},q_i^{X,\ell}\}_{\ell>0} = \mathrm{MLP}(f_i).
\]
Each query $q_i^{B,\ell}$ has the same width as $u_{ij}^{B,\ell}$. We divide both vectors into $F_\ell$ equally sized contiguous blocks. The weight for output channel $k$ is the dot product over the indices $\mathcal B_{\ell k}$ of block $k$,
\begin{align}
  \alpha_{ij}^{B,\ell k}
  &= \sum_{n\in\mathcal B_{\ell k}} q_{i,n}^{B,\ell}\,u_{ij,n}^{B,\ell},
  \qquad B\in\{Y,X\}.
  \label{eq:eq_attention}
\end{align}
These weights give two first-order covariant contributions to the edge message,
\begin{align}
  m_{ij}^{Y,\ell mk} &= \alpha_{ij}^{Y,\ell k}Y^{\ell m}(\hat{\mathbf r}_{ij}), &
  m_{ij}^{X,\ell mk} &= \alpha_{ij}^{X,\ell k}x_j^{\ell mk}.
  \label{eq:first_order_edge_map}
\end{align}
We sum each contribution over neighbors, concatenate the two sums along the channel dimension, and project them back to the width of the residual stream. The map $W_X^{(\ell)}$ includes the learned channel projection and a factor $(\sum_{\ell'>0}F_{\ell'})^{-1/2}$, where the sum counts equivariant channels across degrees. The update is
\begin{align}
  \hat x_i^{\ell m} = x_i^{\ell m} +
  W_X^{(\ell)}\!\left[\sum_{j\in\mathcal N(i)}m_{ij}^{Y,\ell m}\,\bigg\|\,
              \sum_{j\in\mathcal N(i)}m_{ij}^{X,\ell m}\right],
  \label{eq:eq_update}
\end{align}
where $\|$ denotes concatenation and the channel index is implicit. When the input has only invariant features, the edge harmonics alone initialize the equivariant channels. Both contributions transform according to the same degree $\ell$, so their channel mixing preserves equivariance.

\subsection{Readouts for energy and long-range coefficients}
\label{sec:readouts}

For each atom $i$, we concatenate the invariant features $f_i^{(t)}$ from all $L$ interaction layers,
\begin{equation}
    f_i^{\mathrm{out}} = f_i^{(1)} \| \cdots \| f_i^{(L)}.
    \label{eq:readout_features}
\end{equation}
Separate readout functions map $f_i^{\mathrm{out}}$ to scalar quantities such as the atomic energy and, where applicable, the parameters of long-range interactions~\cite{Kabylda2025,cheng2025latent,kim2025les}.

\subsection{Implementation, training and inference benchmarks}

To limit the influence of the software framework on architectural comparisons, we benchmark all architectures in JAX~\cite{jax2018github}. We base our \arch{MACE} implementation on MACE-JAX~\cite{macejax} and our \arch{eSEN} and \arch{ViSNet} implementations on the MLIP library~\cite{brunken2026mlip}. We use cuEquivariance~\cite{nvidia2026cuequivariance} kernels for equivariant operations where applicable. We use AdamW~\cite{loshchilov2019decoupled} for all models trained in this work to keep the optimizer fixed across architectures and maintain consistency with the released checkpoints we compare our own models against. During training, we employ an exponential moving average of the model parameters.

We benchmark inference on periodic water boxes to capture the high neighbor counts typical of condensed-phase molecular simulations. After just-in-time compilation and warm-up, we report the median wall-clock time per atom across batches of repeated evaluations on a single NVIDIA H200 NVL GPU. We set JAX's matrix multiplication precision to \texttt{highest} throughout the benchmarks to avoid reduced-precision multiplication of single-precision inputs. Force timings include energy evaluation and, for conservative models, automatic differentiation. In Fig.~\ref{fig:omol4m}a we separately time the forward pass for energy alone. We precompute neighbor lists to exclude graph construction, whose cost at a given cutoff is largely independent of the model architecture.

We use JAX MD~\cite{jaxmd2020} for periodic production simulations with the learned force fields. For latent Ewald summation (LES) models, we evaluate electrostatic interactions by particle--mesh Ewald summation using JAX-PME~\cite{loche2025longrange} in periodic systems and by direct summation over all atom pairs in isolated molecules. Supplementary Secs.~\ref{sec:training_benchmarks},~\ref{sec:si:timing} and~\ref{sec:si:md} detail the training configurations, model-specific timing protocols and simulation settings.

\section*{Code availability}
We will deposit the model implementation, training and simulation scripts, analysis code and numerical results at \url{https://github.com/jshfu/tas_paper}.

\section*{Acknowledgements}

We thank Adil Kabylda, Àlex Solé, Florian N. Brünig, Igor Poltavsky, and Alexandre Tkatchenko (all at the University of Luxembourg) for insightful discussions.
JF, JM, JTF, KRM, and SC acknowledge support by the German Federal Ministry of Research, Technology and Space (BMFTR) under Grants BIFOLD24B, BIFOLD25B, 01IS18037A, 01IS18025A, and 01IS24087C.
WW and JF acknowledge support from the SPP 2363 molecular machine learning from Deutsche Forschungsgemeinschaft (WE 1863/41-1).
Further, KRM was partly supported by the Institute of Information \& communications Technology Planning \& Evaluation (IITP) grants funded by the Korea government (MSIT) (No. RS-2019-II190079, Artificial Intelligence Graduate School Program of Korea University and No. RS-2024-00457882, AI Research Hub Project) and DFG and HFA.
Correspondence to KRM, WW and SC.

\renewcommand{\bibfont}{\fontsize{9}{10.2}\selectfont}

\clearpage
\onecolumngrid
\setcounter{section}{0}
\setcounter{figure}{0}
\setcounter{table}{0}
\setcounter{equation}{0}
\renewcommand{\theHsection}{si.\arabic{section}}
\renewcommand{\theHfigure}{si.\arabic{figure}}
\renewcommand{\theHtable}{si.\arabic{table}}
\renewcommand{\theHequation}{si.\arabic{equation}}
\setlength{\parindent}{0pt}
\setlength{\parskip}{6pt}
\definecolor{TASColor}{HTML}{00897B}
\definecolor{RelatedColor}{HTML}{707E91}
\renewcommand{\thesection}{S\arabic{section}}
\renewcommand{\thesubsection}{\thesection.\arabic{subsection}}
\renewcommand{\thesubsubsection}{\thesubsection.\arabic{subsubsection}}
\makeatletter
\renewcommand{\p@subsection}{}
\renewcommand{\p@subsubsection}{}
\makeatother
\renewcommand{\thefigure}{S\arabic{figure}}
\renewcommand{\thetable}{S\arabic{table}}
\renewcommand{\theequation}{S\arabic{equation}}

\pdfbookmark[0]{Supporting Information}{supporting-information}
\begin{center}
    {\Large\bfseries Supporting Information\par}
    \medskip
    {\large\bfseries Atom-Wise Capacity Scaling Shifts the Accuracy--Cost Frontier\\
    for Machine Learning Force Fields\par}
    \medskip
    Joshua Futterer, Johannes Maeß, J. Thorben Frank, Klaus-Robert Müller,\\
    Wolfgang Wenzel and Stefan Chmiela
\end{center}

\bigskip
\textbf{Contents}
\newcommand{\sientry}[2]{\par\hyperref[#1]{\ref*{#1}\quad #2}\dotfill\pageref{#1}}
\sientry{sec:si:eqclass}{The tensor-attention stack and related equivariant operations}
\sientry{sec:edge_messages}{Message passing in \sokrates and \soformer}
\sientry{sec:tas_ablation}{Ablation of the tensor-attention stack}
\sientry{sec:training_benchmarks}{Training and evaluation}
\sientry{sec:si:timing}{Inference time and GPU memory}
\sientry{sec:si:md}{Molecular dynamics simulations}
\sientry{sec:si:tables}{Supplementary tables}
\clearpage

\section{The tensor-attention stack and related equivariant operations}
\label{sec:si:eqclass}

Equivariant architectures differ not only in how geometric
information is exchanged between atoms, but also in how the
resulting representations are refined locally at each atom.
We characterize these refinement mechanisms along two
complementary dimensions: the construction of equivariant
features and the generation of their mixing coefficients.

\paragraph{Invariant--covariant decomposition.}
Let $X_i =
\{X_i^{(\ell)}\}_{\ell=0}^{\ell_{\max}}$
denote the atomic representation, with
$X_i^{(\ell)}
\in \mathbb{R}^{F_\ell \times (2\ell+1)}$.
A broad class of equivariant refinement operations can be
expressed in the form
\begin{equation}
    \boxed{
        X_i^{\prime(\ell)}
        =
        \underbrace{
            C_\ell(\mathcal{I}_i)
        }_{\text{invariant coefficients}}
        \quad
        \underbrace{
            B_i^{(\ell)}(X_i)
        }_{\text{equivariant features}}
    }
    \label{eq:invariant_covariant_decomposition}
\end{equation}
where $\mathcal{I}_i$ denotes invariant information extracted
from the atomic representation or supplied as external
context, $C_\ell(\mathcal I_i)$ is a potentially input-dependent
coefficient matrix, and $B_i^{(\ell)}$ is a collection
of covariants transforming according to degree $\ell$.
Parity indices are omitted for clarity.

Equation~\eqref{eq:invariant_covariant_decomposition}
exposes two largely independent architectural design choices:
\begin{enumerate}
    \item \textit{Invariant coefficient expressivity:}
    which invariant information is used to condition the
    coefficients, and how flexibly these coefficients
    parameterize the combination of equivariant features.

    \item \textit{Covariant construction order:}
    which equivariant features are available for combination,
    ranging from the original features to higher-order
    covariants constructed through tensor products.
\end{enumerate}

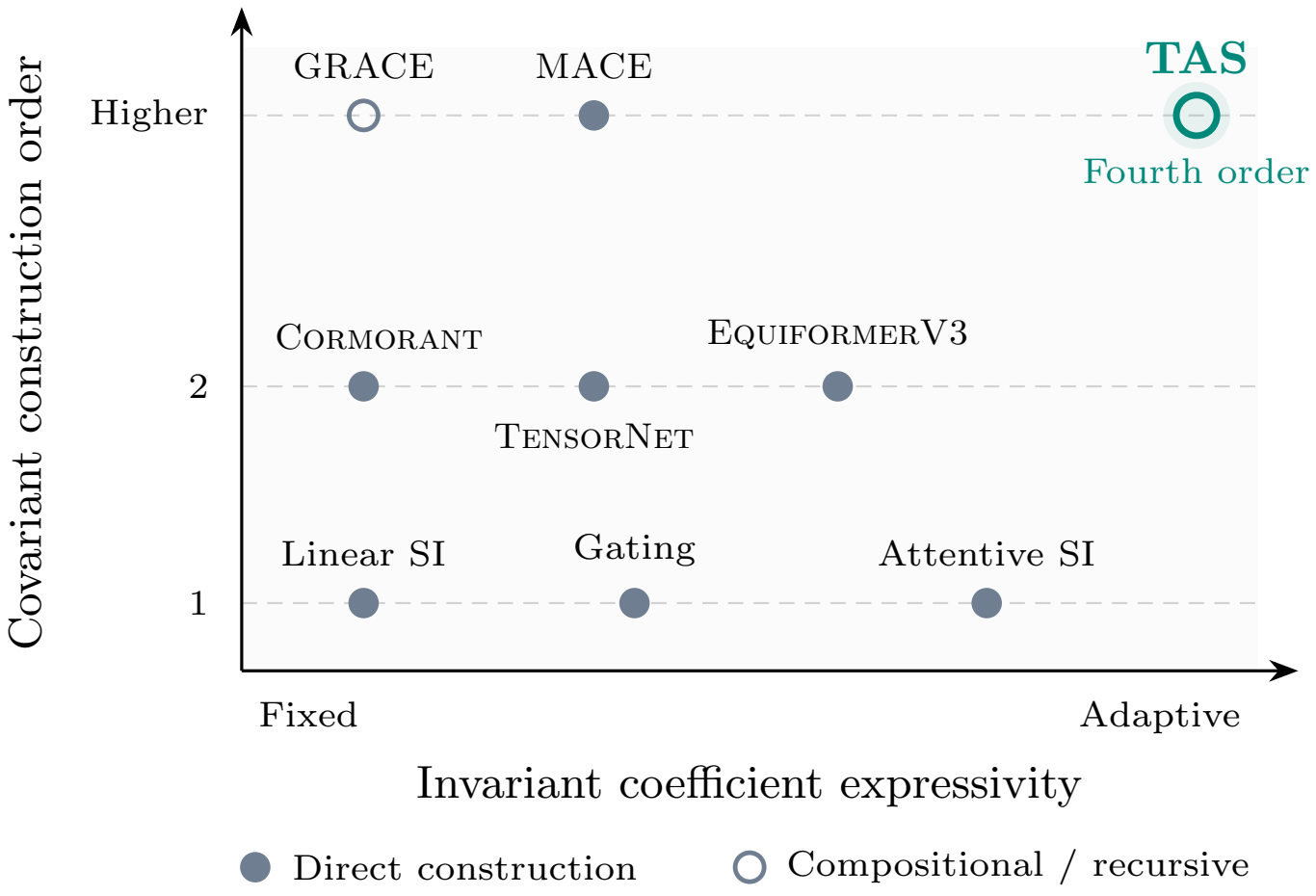
\begin{figure}[H]
    \centering

    \begin{tikzpicture}[
		x=0.93cm,
		y=0.93cm,
		font=\small,
		>=Stealth,
		explicit/.style={
			circle,
			fill=RelatedColor,
			inner sep=2.1pt
		},
		compositional/.style={
			circle,
			draw=RelatedColor,
			line width=0.9pt,
			inner sep=2.0pt
		},
		ours/.style={
			circle,
			draw=TASColor,
			line width=1.3pt,
			inner sep=2.8pt
		},
		model/.style={
			font=\scriptsize,
			text=black
		},
		guide/.style={
			densely dashed,
			gray!35,
			line width=0.4pt
		}
		]

		\fill[gray!3] (0,0) rectangle (7.5,4.6);

		\foreach \y in {0.5,2.1,4.1}{
			\draw[guide] (0,\y) -- (7.5,\y);
		}

		\draw[->,semithick]
		(0,0) -- (7.8,0);
		\draw[->,semithick]
		(0,0) -- (0,4.9);

		\node[anchor=east,font=\scriptsize]
		at (-0.12,0.5) {$1$};
		\node[anchor=east,font=\scriptsize]
		at (-0.12,2.1) {$2$};
		\node[anchor=east,font=\scriptsize]
		at (-0.12,4.1) {Higher};

		\node[rotate=90,font=\small]
		at (-1.6,2.35)
		{Covariant construction order};

		\node[anchor=north west,font=\scriptsize]
		at (0,-0.10) {Fixed};
		\node[anchor=north east,font=\scriptsize]
		at (7.5,-0.10) {Adaptive};

		\node[font=\small]
		at (3.75,-0.85)
		{Invariant coefficient expressivity};

		\node[explicit] (linear) at (0.9,0.5) {};
		\node[model,above=4pt]
		at (linear) {Linear SI};

		\node[explicit] (gating) at (2.9,0.5) {};
		\node[model,above=4pt]
		at (gating) {Gating};

		\node[explicit] (attentive) at (5.5,0.5) {};
		\node[model,above=4pt]
		at (attentive) {Attentive SI};

		\node[explicit] (cormorant) at (0.9,2.1) {};
		\node[model,above=4pt,xshift=3pt]
		at (cormorant) {\arch{Cormorant}};

		\node[explicit] (tensornet) at (2.6,2.1) {};
		\node[model,below=4pt]
		at (tensornet) {\arch{TensorNet}};

		\node[explicit] (equiformer) at (4.4,2.1) {};
		\node[model,above=4pt]
		at (equiformer) {\arch{EquiformerV3}};

		\node[compositional] (grace) at (0.9,4.1) {};
		\node[model,above=4pt]
		at (grace) {\arch{GRACE}};

		\node[explicit] (mace) at (2.6,4.1) {};
		\node[model,above=4pt]
		at (mace) {\arch{MACE}};

		\fill[TASColor,opacity=0.08]
		(7.05,4.1) circle (0.23cm);

		\node[ours] (tas) at (7.05,4.1) {};

		\node[
		font=\small\bfseries,
		text=TASColor,
		above=5pt
		] at (tas) {TAS};

		\node[
		font=\scriptsize,
		text=TASColor,
		below=5pt
		] at (tas) {Fourth order};

		\node[explicit] at (0.1,-1.45) {};
		\node[
		anchor=west,
		font=\scriptsize
		] at (0.25,-1.45)
		{Direct construction};

		\node[compositional] at (3.75,-1.45) {};
		\node[
		anchor=west,
		font=\scriptsize
		] at (3.9,-1.45)
		{Compositional / recursive};

	\end{tikzpicture}

    \caption{
        Classification of equivariant refinement
        mechanisms along two complementary axes:
        covariant construction order and invariant coefficient
        expressivity.
        Static and invariant-conditioned self-interactions
        combine existing covariants, whereas tensor-product
        operations construct additional covariants.
        \arch{MACE} employs explicit higher-order product bases,
        while \arch{GRACE} and TAS employ recursive or compositional
        constructions.
        TAS reaches fourth-order covariants through two
        successive quadratic tensor products, interleaved
        with channel mixing conditioned jointly on invariant
        correlations across all angular degrees.
        This factorized construction does not necessarily
        span the full fourth-order covariant space.
        Positions indicate qualitative architectural
        differences, not a strict expressivity ranking.
    }
    \label{fig:equivariant_refinement_taxonomy}
\end{figure}

These dimensions distinguish mechanisms that adaptively
recombine existing geometric features from those that
construct additional geometric features.
Figure~\ref{fig:equivariant_refinement_taxonomy}
provides a qualitative overview of this design space,
while Table~\ref{tab:equivariant_refinement}
details the covariant construction and invariant
coefficient generation of representative architectures.

\begin{table}[!htbp]
    \centering
    \small

    \caption{
        Comparison of equivariant refinement mechanisms.
        We distinguish the construction of covariants from
        the invariant information and parameterization used
        to generate their mixing coefficients.
        The covariant order refers to the polynomial
        construction with invariant coefficients treated
        separately, rather than the polynomial order of
        the complete nonlinear operation.
    }

    \label{tab:equivariant_refinement}

    \begin{tblr}{
			width=\textwidth,
			colspec={
				X[0.30,l]
				X[0.30,l]
				X[0.30,l]
				X[0.10,c]
			},
			column{1}={leftsep=0pt},
			column{4}={rightsep=0pt},
			row{1}={font=\bfseries},
			hline{1,Z}={0.8pt},
			hline{2}={0.5pt},
			hline{3-Z}={0.3pt,gray!25},
		}

		Models
		& Covariant construction
		& Invariant coefficient generation
		& Order \\

		TFN, NequIP, MACE
		\cite{thomas2018tensor,batzner2022nequip,batatia2022mace}
		& Linear self-interaction
		& Static channel mixing
		& $1$ \\

		TFN, GVP, PaiNN
		\cite{thomas2018tensor,jing2021learning,schutt2021painn}
		& Existing covariants
		& Norm- and scalar-conditioned gates
		& $1$ \\

		NequIP, Equiformer
		\cite{batzner2022nequip,liao2023equiformer}
		& Existing covariants
		& Scalar-conditioned gates
		& $1$ \\

		SE(3)-Transformer
		\cite{fuchs2020se3}
		& Existing covariants
		& Same-degree correlation-conditioned mixing
		& $1$ \\

		Cormorant
		\cite{anderson2019cormorant}
		& Quadratic self-tensor products
		& Static coefficients
		& $2$ \\

		TensorNet
		\cite{simeon2023tensornet}
		& Cartesian tensor products
		& Norms and scalars
		& $2^\dagger$ \\

		EquiformerV3
		\cite{liao2026equiformerv3}
		& Spherical-domain products
		& Scalar-conditioned gates
		& $2$ \\

		EquiformerV2
		\cite{liao2024equiformerv2}
		& Spherical-domain nonlinearity
		& Implicit in activation
		& --- \\

		MACE
		\cite{batatia2022mace}
		& Explicit higher-order product basis
		& Species-dependent coefficients
		& $\nu_{\max}$ \\

		GRACE
		\cite{bochkarev2024grace,lysogorskiy2026grace}
		& Recursive sparse tensor products
		& Learned basis coefficients
		& $\nu_{\max}$ \\

		\textbf{TAS}
		& \textbf{Compositional tensor products}
		& \textbf{All-degree correlation-conditioned mixing
			and scalar gating}
		& $\mathbf{4}^\ast$ \\

	\end{tblr}

    \vspace{2pt}
    \parbox{\textwidth}{
        \footnotesize
        $^\dagger$ Order of the representative quadratic
        tensor refinement, rather than the maximum effective
        order of the complete TensorNet interaction block.
        $^\ast$ Fourth-order covariants are constructed
        compositionally through two quadratic tensor products.
        The resulting covariant space is constrained by
        intermediate angular degrees and channel dimensions.
    }
\end{table}

\subsection{Invariant-conditioned feature mixing}
\label{sec:invariant_conditioned_feature_mixing}

When the covariant basis consists of the original features,
i.e.,
$B_i^{(\ell)}=X_i^{(\ell)}$,
Eq.~\eqref{eq:invariant_covariant_decomposition}
reduces to degree-wise channel mixing,
\begin{equation}
    X_i^{\prime(\ell)}
    =
    A_i^{(\ell)} X_i^{(\ell)},\qquad A_i^{(\ell)}=C_\ell(\mathcal I_i).
    \label{eq:invariant_conditioned_mixing}
\end{equation}
Equivariance is preserved provided that
$A_i^{(\ell)}$ is invariant and acts identically
on all $2\ell+1$ representation components.

We distinguish the invariant inputs according to
\begin{align}
    \mathcal{I}_i^{(\ell)}
    &=
    \Phi_\ell(X_i^{(\ell)}),
    \\
    \mathcal{I}_i^{\mathrm{all}}
    &=
    \bigl(
    \mathcal{I}_i^{(0)},\ldots,
    \mathcal{I}_i^{(\ell_{\max})}
    \bigr),
\end{align}
where $\Phi_\ell$ extracts invariant quantities from
features of degree $\ell$, such as norms or inner products.
For $\ell=0$, the scalar features themselves already
provide invariant information.

\paragraph{Static channel mixing.}
Linear self-interactions in tensor field
networks (\arch{TFN})~\cite{thomas2018tensor}, \arch{NequIP}
\cite{batzner2022nequip}, and \arch{MACE}~\cite{batatia2022mace}
combine features of the same degree using fixed learned
coefficients,
\begin{equation}
    A_i^{(\ell)}
    =
    W^{(\ell)}.
\end{equation}
The coefficients are independent of the evolving geometric
representation, although some architectures additionally
condition them on atomic species.

\paragraph{Invariant gating.}
Gated nonlinearities introduce representation-dependent
modulation of equivariant features.
Norm-based mechanisms, as employed in \arch{TFN},
geometric vector perceptrons (\arch{GVP})
\cite{jing2021learning}, and \arch{PaiNN}~\cite{schutt2021painn},
derive their gates from invariant feature magnitudes,
potentially in combination with learned scalars.
Scalar-gated architectures such as \arch{NequIP} and \arch{Equiformer}
\cite{liao2023equiformer} instead derive the gates from
learned scalar channels.

Both mechanisms can be represented schematically as
\begin{equation}
    A_i^{(\ell)}
    =
    W_2^{(\ell)}
    \operatorname{diag}
    \bigl(g_\ell(\mathcal{I}_i)\bigr)
    W_1^{(\ell)}.
    \label{eq:gated_channel_mixing}
\end{equation}
The invariant-dependent operator is parameterized through
channel-wise modulation in a learned feature space.

\paragraph{Correlation-conditioned channel mixing.}
In the \arch{SE(3)-Transformer}~\cite{fuchs2020se3}, attentive self-interaction
generates channel-mixing coefficients from pairwise
inner products of equivariant features,
\begin{align}
    I_i^{(\ell)}
    &=
    X_i^{(\ell)} X_i^{(\ell)\top},
    \\
    A_i^{(\ell)}
    &=
    \mathcal{F}_\ell
    \bigl(I_i^{(\ell)}\bigr).
    \label{eq:attentive_self_interaction}
\end{align}
Unlike conventional channel gating, this mechanism
directly generates mixing coefficients from geometric
correlations. The conditioning is performed separately
for each angular degree.

All of the above mechanisms share a common structural
property: although their coefficients may depend
nonlinearly on the atomic representation, their output
at a given degree remains within the span of the input
features of that degree,
\begin{equation}
    \operatorname{rowspan}
    \bigl(X_i^{\prime(\ell)}\bigr)
    \subseteq
    \operatorname{rowspan}
    \bigl(X_i^{(\ell)}\bigr).
    \label{eq:covariant_span}
\end{equation}
Consequently, increasing the expressivity of the invariant
coefficient generator alone does not introduce covariants
outside this span.

\subsection{Higher-order covariant construction}
\label{sec:higher_order_covariant_construction}

Tensor-product-based nonlinearities overcome the
restriction in Eq.~\eqref{eq:covariant_span} by coupling
equivariant features of potentially different angular
degrees. We denote the Clebsch--Gordan product projected
onto output degree $\ell$ by
$[\cdot\otimes\cdot]^{(\ell)}$.

\paragraph{Quadratic covariant construction.}
\arch{Cormorant}~\cite{anderson2019cormorant} introduces
atom-wise self-tensor products of equivariant features,
which can be expressed schematically as
\begin{equation}
    B_i^{(\ell)}
    =
    \bigl[
    X_i
    \otimes
    X_i
    \bigr]^{(\ell)}.
    \label{eq:quadratic_covariants}
\end{equation}
The resulting quadratic covariants are combined using
learned coefficients.
\arch{TensorNet}~\cite{simeon2023tensornet} similarly constructs
quadratic covariants using products of Cartesian tensor
representations.

\arch{EquiformerV3}~\cite{liao2026equiformerv3} uses a scalar sigmoid gate
to modulate a quadratic product in its SwiGLU-$S^2$ activation.
Writing $\mathcal{S}$ and $\mathcal{S}^{-1}$ for spherical harmonic
synthesis and analysis, the quadratic part is
\begin{equation}
    B_i^{(\ell)}
    =
    \left[\mathcal{S}^{-1}\left(
    \mathcal{S}(X_{i,1})\odot\mathcal{S}(X_{i,2})
    \right)\right]^{(\ell)}.
    \label{eq:spherical_quadratic_coupling}
\end{equation}
Pointwise multiplication on the sphere gives Gaunt coefficients,
which vanish for odd $\ell_1+\ell_2+\ell$~\cite{xie2025price}.
The gated tensor coupling in Section~\ref{sec:tas_classification} also
uses a scalar sigmoid gate, but explicitly weights Clebsch--Gordan
paths, including mixed-degree couplings such as $1\otimes 2\to 2$.

Spherical nonlinearities such as the separable $S^2$ activation
of \arch{EquiformerV2}~\cite{liao2024equiformerv2} also couple different
angular degrees implicitly. Since these nonlinearities
are generally non-polynomial, they do not have a
well-defined finite covariant construction order.

\paragraph{Explicit higher-order construction.}
\arch{MACE}~\cite{batatia2022mace} systematically extends
quadratic feature coupling to higher product orders.
Starting from aggregated equivariant atomic features
$\mathcal M_i$ from Eq.~\eqref{eq:message_passing}, its product basis takes the form
\begin{equation}
    B_i^{(\ell)}
    =
    \bigoplus_{\nu=1}^{\nu_{\max}}
    \left[
    \mathcal M_i^{\otimes\nu}
    \right]_{\mathrm{CG}}^{(\ell)},
    \label{eq:explicit_higher_order_basis}
\end{equation}
where generalized Clebsch--Gordan coefficients
couple $\nu$ features to output degree $\ell$.
The resulting covariants are combined using learned,
potentially species-dependent coefficients.

This construction introduces higher-order geometric
correlations directly within a single message-passing
layer, with a configurable maximum product order
$\nu_{\max}$.

\paragraph{Compositional higher-order construction.}
An alternative to directly parameterizing higher-order
product bases is to construct higher-order covariants
through successive lower-order coupling operations.

\arch{GRACE}~\cite{bochkarev2024grace,lysogorskiy2026grace}
employs such a construction through recursive evaluation
of the atomic cluster expansion (ACE).
Equivariant summation and sparse Clebsch--Gordan
coupling operations are composed to construct
higher-order basis functions from lower-order
intermediate representations.
In particular, the \arch{GRACE} foundation models construct
ACE product bases up to fourth order within each
recursive ACE evaluation.

This factorized construction avoids directly
parameterizing a general higher-order coupling tensor.
Its accessible covariant space depends on the selected
coupling paths, intermediate angular degrees, and
channel dimensions.

\arch{GRACE} additionally extends these local product bases
to semilocal tree-graph basis functions through recursion
across message-passing layers.
Here, we distinguish this spatial recursion from the
atom-wise recursive construction of the ACE product
basis itself.

\subsection{Tensor-attention stack}
\label{sec:tas_classification}

At each atom, the tensor-attention stack (TAS) applies geometric
self-attention (GSA) between two gated tensor couplings (GTCs),
\begin{equation}
    \operatorname{TAS}=\operatorname{GTC}_2\circ
    \operatorname{GSA}\circ\operatorname{GTC}_1.
    \label{eq:tas_composition}
\end{equation}

\paragraph{Gated tensor coupling.}
Let $z_{ic}^{(\ell)}$ denote row $c$ of the projected features
$Z_i^{(\ell)}=W_{\mathrm{in}}^{(\ell)}X_i^{(\ell)}$.
For each channel $c=1,\ldots,D_{\mathrm{GTC}}$, the symmetric tensor
product in Eq.~\eqref{eq:gtc_update} is
\begin{equation}
    t_{ic}^{(\ell)}
    =\sum_{(\ell_1,\ell_2)\in\mathcal{P}_\ell}
    w_{c,\ell_1,\ell_2}^{(\ell)}
    \left[z_{ic}^{(\ell_1)}\otimes
          z_{ic}^{(\ell_2)}\right]^{(\ell)}.
    \label{eq:gtc_paths}
\end{equation}
The weights are learned and shared across atoms. The paths in $\mathcal{P}_\ell$
satisfy $|\ell_1-\ell_2|\leq\ell\leq\ell_1+\ell_2$. Both factors come from
the same representation, so we retain only $\ell_1\leq\ell_2$ and omit
odd $\ell$ for $\ell_1=\ell_2$, where the product vanishes by antisymmetry.

The rows $t_{ic}^{(\ell)}$ form $T_i^{(\ell)}$.
The scalar channels receive an additional contribution before
the output projection,
\begin{equation}
    X_i^{\prime(0)}=X_i^{(0)}
    +W_{\mathrm{out}}^{(0)}
    \left[g_i\odot
    (W_{\mathrm{mix}}^{(0)}T_i^{(0)})
    +Z_i^{(0)}\odot\operatorname{SiLU}(Z_i^{(0)})\right].
    \label{eq:gtc_scalar}
\end{equation}

\paragraph{Invariant conditioning across angular degrees.}
For GSA input $X_i$ (the first GTC's output), the dense update at $\ell>0$ is
\begin{equation}
    I_i^{(\ell')}=X_i^{(\ell')}X_i^{(\ell')\top},\qquad
    \{A_i^{(\ell)}\}_\ell=f\left(\{I_i^{(\ell')}\}_{\ell'=0}^{\ell_{\max}}\right),
    \qquad X_i^{\prime(\ell)}=A_i^{(\ell)}X_i^{(\ell)}.
    \label{eq:tas_dense_mixing}
\end{equation}
All degrees $\ell'$ condition each $A_i^{(\ell)}$.

\paragraph{Fourth-order invariants and covariants.}
For stack input $X_i$, correlating quadratic channels $a,b$ of the first GTC gives fourth-order invariants such as
\begin{equation}
    \left\langle
    [X_i\otimes X_i]^{(\ell)}_a,
    [X_i\otimes X_i]^{(\ell)}_b
    \right\rangle.
    \label{eq:tas_fourth_order_invariants}
\end{equation}
The residual adds second-order correlations between input features and third-order correlations between input and quadratic features. After GSA, the second GTC can couple two quadratic features to give a fourth-order covariant,
\begin{equation}
    \left[
    [X_i\otimes X_i]^{(\ell_1)}
    \otimes
    [X_i\otimes X_i]^{(\ell_2)}
    \right]^{(\ell)}.
    \label{eq:tas_fourth_order_covariants}
\end{equation}
The intermediate degrees, channel widths and channel-wise products
restrict the accessible coupling paths. As in Eq.~\eqref{eq:invariant_covariant_decomposition},
we count the order of the covariants separately from their
invariant-dependent coefficients. The gates and GSA make the full
TAS update non-polynomial.

\paragraph{Efficient correlation and mixing operators.}
In the dense formulation of Eq.~\eqref{eq:tas_dense_mixing}, computing channel correlations and predicting mixing matrices both scale quadratically in $F_\ell$. Because the Gram matrix is symmetric, a full matrix product computes each off-diagonal correlation twice. Evaluating only the upper triangle can introduce irregular memory access. We therefore apply a learned channel projection $P^{(\ell)}\in\mathbb R^{r_\ell^{\mathrm{in}}\times F_\ell}$ to one copy of the GSA input $X_i^{(\ell)}$,
\begin{equation}
    \widetilde I_i^{(\ell)}
    = X_i^{(\ell)}\bigl(P^{(\ell)}X_i^{(\ell)}\bigr)^\top .
    \label{eq:si:low_rank_contractions}
\end{equation}
This retains correlations between the original channels and learned combinations of them using $F_\ell r_\ell^{\mathrm{in}}$ entries, without forming the full Gram matrix. By default, we use $r_\ell^{\mathrm{in}}=F_\ell/2$ for $\ell>0$ and choose lower ranks for scalar features and for equivariant features in larger models.

For $\ell>0$, we concatenate the projected contractions directly with the scalar contractions. For $r_\ell^{\mathrm{in}}=1$ ($\ell=3$ in TAS-XS), we use the squared channel norms instead of a learned input projection. Only in the dense angular case (\soformer-S) do we apply a learned affine map followed by SiLU to the flattened Gram matrix before concatenation. The shared MLP maps the concatenated features to the conditioning vector $h_i$ in Eq.~\eqref{eq:dynamic_interaction_generator}.

To reduce the number of mixing coefficients predicted for equivariant channels ($\ell>0$), we use a second, independent projection $Q^{(\ell)}\in\mathbb R^{r_\ell^{\mathrm{out}}\times F_\ell}$. We factorize $A_i^{(\ell)}=M_i^{(\ell)}Q^{(\ell)}$, where the degree-specific output head predicts $M_i^{(\ell)}\in\mathbb R^{F_\ell\times r_\ell^{\mathrm{out}}}$ from $h_i$. We apply the two factors in sequence,
\begin{equation}
    X_i^{\prime(\ell)}
    =M_i^{(\ell)}\bigl(Q^{(\ell)}X_i^{(\ell)}\bigr).
    \label{eq:si:low_rank_dynamic_update}
\end{equation}
The input and output ranks can be chosen independently. By default we set $r_\ell^{\mathrm{in}}=r_\ell^{\mathrm{out}}$ for simplicity, unless stated otherwise.

For the scalar channels ($\ell=0$), we make two modifications. First, the shared MLP generates a new feature vector $\tilde f_i\in\mathbb R^{F_0}$ alongside $h_i$. Second, we parameterize $A_i^{(0)}$ as a block-diagonal matrix. The scalar output head predicts $B$ square blocks $M_{i,b}^{(0)}\in\mathbb R^{d\times d}$ from the same conditioning vector $h_i$ used to generate the factors $M_i^{(\ell)}$ for $\ell>0$. With $d=F_0/B$, the scalar update is
\begin{equation}
    \begin{aligned}
        A_i^{(0)} &= \operatorname{diag}\!\left(M_{i,1}^{(0)},\ldots,M_{i,B}^{(0)}\right),\\
        f_i' &= A_i^{(0)}\tilde f_i .
    \end{aligned}
    \label{eq:scalar_dynamic_update}
\end{equation}

Before mixing, we divide each factor $M_i^{(\ell)}$ for $\ell>0$ and each scalar block $M_{i,b}^{(0)}$ with $d>1$ by its own Frobenius norm, with a small numerical stabilizer. This controls the overall scale of the predicted coefficients while preserving their relative values and avoids numerical instabilities due to feature magnitude amplification.

\subsection{Comparison of refinement mechanisms}
\label{sec:refinement_comparison}

Static self-interactions, gated nonlinearities and attentive self-interactions
differ primarily in how they weight existing covariants
(Fig.~\ref{fig:equivariant_refinement_taxonomy}, Table~\ref{tab:equivariant_refinement}).
\arch{MACE} and \arch{GRACE} construct additional covariants through explicit product
bases and recursive coupling, respectively. TAS uses two quadratic GTCs
and conditions the intervening channel mixing on correlations across
all degrees, without additional message-passing steps.

Sufficiently wide gated operators can
also parameterize general channel-mixing matrices, and constructions of
the same order can span different covariant spaces.

\clearpage
\section{Message passing in \sokrates and \soformer}
\label{sec:edge_messages}

\begin{figure}[H]
    \centering
    \includegraphics[width=.83\linewidth]{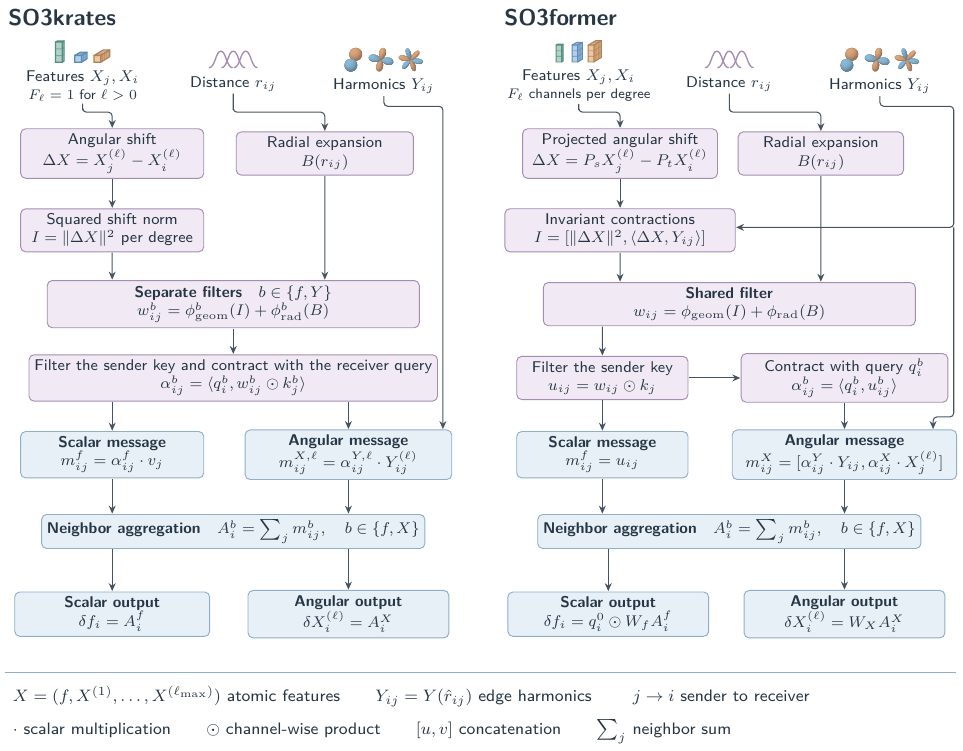}
    \caption{\sokrates{} uses one channel per degree $\ell>0$ and separate filters for scalar and angular messages. The two-branch \soformer{} variant shown here reuses the scalar message $u_{ij}$ to weight both edge harmonics and the sender's equivariant features. $X_i$ denotes the full atomic representation, with scalar features $f_i=X_i^{(0)}$ and angular features $X_i^{(\ell)}$ for $\ell>0$. $I$ collects the edge invariants, and $A_i^b$ denotes the neighbor sum for branch $b$. The angular message $m_{ij}^X$ concatenates the two contributions in Eq.~\eqref{eq:first_order_edge_map}. $q$, $k$ and $v$ denote scalar queries, keys and values. Normalization factors and radial cutoffs are implicit.}
    \label{fig:message_passing_models}
\end{figure}

On each edge $j\to i$, Eq.~\eqref{eq:invariant_covariant_decomposition} applies to messages built from $X_i$, $X_j$, the distance $r_{ij}$ and the edge harmonics $Y_{ij}^{(\ell)}=(Y^{\ell m}(\hat{\mathbf r}_{ij}))_{m=-\ell}^{\ell}$.
\soformer leverages the lightweight structure of the \sokrates{} architecture~\cite{Frank2024} in the construction of inter-atom messages but extends it by transmitting sender features and using the alignment of the feature shift with the edge harmonics (Fig.~\ref{fig:message_passing_models}).
Counting each angular feature or harmonic as one factor, both models use first-order covariants and second-order invariants.

{\centering
    \begin{tabular}{@{}lcc@{}}
        \toprule
        & \sokrates{} & \soformer \\
        \midrule
        First-order covariants & $Y_{ij}^{(\ell)}$ & $Y_{ij}^{(\ell)},\ x_j$ \\
        Second-order invariants & $\langle\Delta x,\Delta x\rangle$
        & $\langle\Delta x,\Delta x\rangle,\ \langle\Delta x,Y_{ij}^{(\ell)}\rangle$ \\
        \bottomrule
    \end{tabular}
    \par}

At fixed $\ell>0$, $x_j$ and $\Delta x$ denote one channel each of $X_j^{(\ell)}$
and $P_s^{(\ell)}X_j^{(\ell)}-P_t^{(\ell)}X_i^{(\ell)}$.
The channel projections are identities in \sokrates{} and learned in \soformer.
Inner products sum over $m$.

\clearpage

\section{Ablation of the tensor-attention stack}
\label{sec:tas_ablation}
We varied the atom-wise refinement block while keeping the message-passing
backbone and training recipe fixed. The controls use GSA alone, one GTC
with or without channel mixing before the gate, or two consecutive GTCs.
We swept the conditioning width of GSA-only blocks and the tensor-product
width of GTC-only blocks. In TAS, GSA sits between two GTCs. We widened both
GTCs from 48 to 136 channels at a fixed GSA conditioning width of 112.
We also tested a TAS with separate conditioning MLPs by angular degree,
and a compact TAS that keeps the GTCs at width 48, reduces the GSA
conditioning width to 48, and halves the GSA scalar and angular ranks.
Table~\ref{tab:omol_nodewise_hyperparameters} lists all 15 configurations.

\begin{figure}[H]
    \centering
    \includegraphics[width=\linewidth]{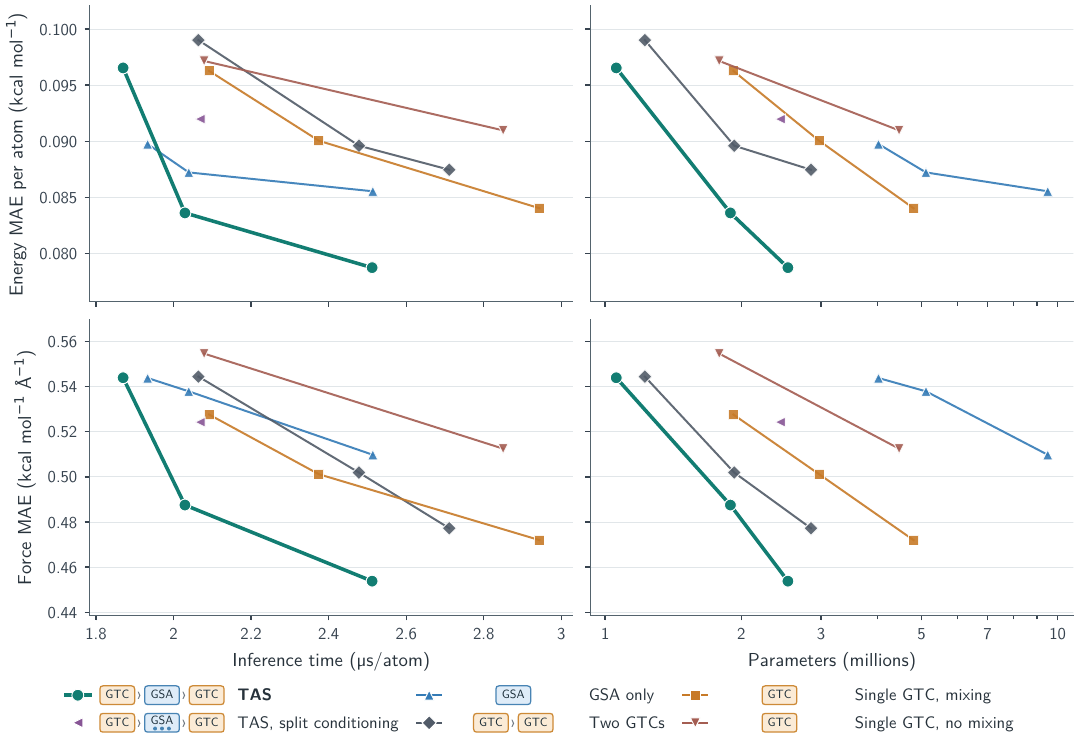}
    \caption{\textbf{OMol-4M atom-wise ablation.} Energy and Cartesian force MAEs
        versus energy-and-force inference time (left) and trainable parameters
        (right). We evaluated the EMA weights of all variants after 20 epochs on the same 138,101 OMol25
        validation structures. Legend diagrams show the sequence of gated tensor couplings
        (GTC) and geometric self-attention (GSA). Dots mark separate conditioning
        MLPs. Lines connect width sweeps. The highlighted TAS line also includes
        the smallest model, which reduces both GSA conditioning width and projection ranks.}
    \label{fig:omol_nodewise_blocks}
\end{figure}

\begin{figure}[htbp]
    \centering
    \includegraphics[width=.82\linewidth]{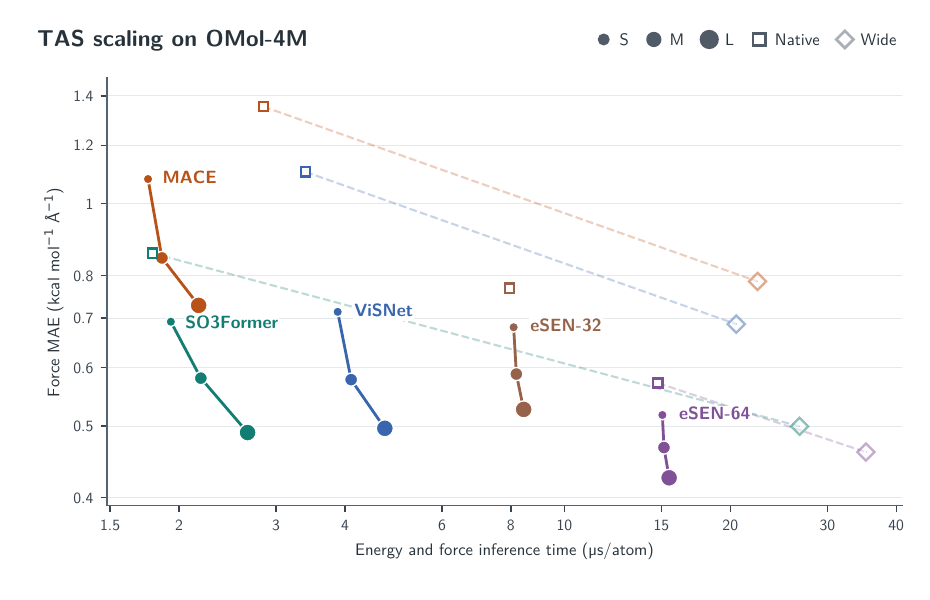}
    \caption{\textbf{Accuracy and inference cost of TAS across architectures.}
    All 24 models from Fig.~\ref{fig:dynamic_scaling}b are shown
    on common logarithmic axes. Solid lines connect the three TAS sizes
    (S, M and L; filled circles) at fixed message width. Dashed lines connect
    native models (open squares) to their wider counterparts (faint diamonds)
    where available. The two \arch{eSEN} series use
    32 and 64 channels, respectively.}
    \label{fig:tas_only}
\end{figure}

TAS gives the best trade-off between energy and force accuracy and both
inference time and parameter count among the configurations tested
(Fig.~\ref{fig:omol_nodewise_blocks}). At comparable cost, the width-48 TAS
with GSA width 112 reduces the energy MAE per atom from 0.0963 to
$0.0836\,\mathrm{kcal\,mol^{-1}}$ and the force MAE from 0.528 to
$0.488\,\mathrm{kcal\,mol^{-1}}\,\text{\AA}^{-1}$ relative to the single
width-288 GTC with pre-gate mixing. The width-136 TAS achieves the lowest
errors ($0.0787\,\mathrm{kcal\,mol^{-1}}$ per atom and
$0.454\,\mathrm{kcal\,mol^{-1}}\,\text{\AA}^{-1}$) at $2.51\,\mu\mathrm{s}$/atom
and 2.53 million parameters.

\clearpage

\section{Training and evaluation}\label{sec:training_benchmarks}
\subsection{Training protocol and loss functions}\label{sec:si:losses}
We implemented the models in JAX~\cite{jax2018github} and Flax~\cite{flax2020github},
adapting MACE-JAX v0.2.0~\cite{macejax} for \arch{MACE} and MLIP
v0.2.0~\cite{brunken2026mlip} for \arch{ViSNet} and \arch{eSEN}.
We trained our models with AdamW~\cite{loshchilov2019decoupled}
using a weight decay of $10^{-3}$. We clipped the global gradient norm at
100 for OMol-4M and at 1 for SPICE and \arch{SO3LR}. For evaluation we used
the exponential moving average of the parameters (decay 0.999) at the end
of the stated training period. The OMol-4M and \arch{SO3LR} models encode
total charge and spin.

For OMol-4M and SPICE, we subtracted elemental reference energies and
trained on residual energies and forces. Let $B$ be the number of structures
in a batch, $N_b$ the number of atoms in structure $b$, and $\Delta$ the
difference between prediction and reference. We minimized
\begin{align}
 \mathcal L_{EF} &= \lambda_E\mathcal L_E+\lambda_F\mathcal L_F,\\
 \mathcal L_E &= \frac{1}{B}\sum_{b=1}^{B}\frac{|\Delta E_b|}{N_b s_E},
 &\mathcal L_F &= \frac{\sum_{b=1}^{B}\sum_{i=1}^{N_b}
 \lVert\Delta\mathbf F_{bi}\rVert_2}{s_F\sum_{b=1}^{B} N_b}.
\end{align}
Each structure contributes equally to the energy loss, whereas each atom
contributes equally to the force loss. In the units used here, the OMol-4M
loss scales are $s_E=23.06055\,\mathrm{kcal\,mol^{-1}}$ and
$s_F=23.06055\,\mathrm{kcal\,mol^{-1}}\,\text{\AA}^{-1}$, with
$(\lambda_E,\lambda_F)=(10,5)$. For SPICE, $s_E$ and $s_F$ are the standard
deviations of residual energy per atom and Cartesian force components,
respectively, estimated from 1,024 randomly sampled training structures.
The force MAE reported for evaluation averages absolute Cartesian component
errors rather than vector norms.

\subsection{OMol-4M scaling and ablation}\label{sec:si:omol}\label{sec:si:omol_scaling}
We trained all variants from scratch on the four-million-structure subset
of OMol25~\cite{levine2025open} at a constant learning rate of $10^{-3}$.
The reference calculations used $\omega$B97M-V/def2-TZVPD~\cite{mardirossian2016wb97mv,rappoport2010property,weigend2005balanced}.
We subtracted elemental reference energies in double precision before
converting the residuals to single precision. We evaluated both experiments
on the same random sample of 138,101 validation structures, reporting
energy errors per atom and force errors per component.

For each backbone in Fig.~\ref{fig:dynamic_scaling}b, we widened the
messages while retaining the native atomic update or varied the internal
capacity of TAS (S, M and L) at fixed message width
(Tables~\ref{tab:omol_scaling_esen}--\ref{tab:omol_scaling_so3former}).
We evaluated all 24 models after 10 epochs. For \arch{eSEN}, we varied TAS
capacity at both 32 and 64 channels. The GTCs in the 32-channel
\arch{eSEN} models and in \arch{MACE} retained natural parity $(-1)^\ell$.
The 64-channel \arch{eSEN} models, \arch{ViSNet} and \soformer used
unrestricted $\mathrm{SO}(3)$ couplings. At $\ell_{\max}=2$ this adds
the $1\otimes 2\to 2$ coupling. The two \arch{eSEN} series therefore
differ in both width and parity restriction.

The size labels refer to the internal TAS configuration within each
backbone. The angular ranks apply to both input and output projections
at each retained degree. For \soformer, widths are listed in order of
increasing angular degree, starting at $\ell=0$; for the other models,
the same width applies to all degrees. Table~\ref{tab:tas_cost} gives
the parameter counts and validation errors for all configurations.
In the \soformer{} rings, we count the two tensor-product
modules as GTC, the remaining parameters of the stack as GSA and all
other parameters, including the surrounding layer normalizations, as
backbone parameters. The backbone has 425,768 parameters at all three sizes.

In the ablation
(Fig.~\ref{fig:omol_nodewise_blocks}), we varied only the refinement block
and trained for 20 epochs (Table~\ref{tab:omol_nodewise_hyperparameters}).

\subsection{\arch{SO3LR} small-to-large transfer}\label{sec:si:so3lr_s2l}
We trained the eight variants in Fig.~\ref{fig:dynamic_scaling}c on the
same random 98\% split of the \arch{SO3LR} dataset~\cite{Kabylda2025}
(3,779,512 structures) for 40 epochs.
The reference calculations used PBE0+MBD~\cite{adamo1999pbe0,tkatchenko2012mbd} with the tight basis and integration grids in FHI-aims~\cite{Kabylda2025}.
The message-passing (MP) scaling series widens the message channels while
keeping static channel mixing. The TAS series keeps the baseline message
widths and increases the tensor-product and conditioning widths.
Within each series, XS, S, M and L denote increasing model size
(Table~\ref{tab:so3lr_s2l_hyperparameters}). TAS-XS also uses lower projection ranks
and 48 scalar blocks instead of six.

Following the original \arch{SO3LR} training protocol, we fitted forces, molecular dipoles $\boldsymbol\mu$ and atomic Hirshfeld
volume ratios $h$, without fitting energies. For fully labelled structures,
the objective was
\begin{equation}
 \mathcal L_{\mathrm{SO3LR}} =
 \frac{1}{B}\sum_{b=1}^{B}\left[
 \frac{10}{3N_b}\sum_{i=1}^{N_b}\lVert\Delta\mathbf F_{bi}\rVert_2^2
 +\frac{1}{3}\left\lVert\frac{\Delta\boldsymbol\mu_b}{N_b}\right\rVert_2^2
 +\frac{1}{N_b}\sum_{i=1}^{N_b}(\Delta h_{bi})^2\right].
\end{equation}
For missing labels, we averaged each atomic term over labelled atoms within
each structure and then over structures with that target. We averaged the
dipole term over available Cartesian components. We evaluated transfer by
pooling all force components across the 5,624 GeMS fragments of solvated
crambin~\cite{unke2024gems} and computing their root-mean-square error.

\subsection{Vibrational frequencies and intermolecular interaction energies}
\label{sec:si:molecular}
We compared the original \arch{SO3LR} model with MP-L and TAS-L using
published PBE0+MBD reference data for both benchmarks.

\textbf{QVib.} For each of the 1,366 conformers in QVib~\cite{suarezdou2026qvib},
we started from the reference equilibrium geometry and relaxed it separately
with MP-L and TAS-L using L-BFGS until the largest atomic force norm
fell below $0.1153\,\mathrm{kcal\,mol^{-1}}\,\text{\AA}^{-1}$. We obtained the Cartesian Hessian by
central differences of the forces using displacements of $\pm0.01$\,\AA{},
symmetrized it, and diagonalized the mass-weighted Hessian. We represented
imaginary frequencies by negative values. We compared the ordered spectra
over all $3N$ modes, including the near-zero translational and rotational
modes, without a separate projection. For the original \arch{SO3LR} model
we used the frequencies supplied by QVib. We averaged absolute frequency
errors over modes within each conformer and then equally over conformers.

\textbf{QUID.} For each of the 42 equilibrium complexes in
QUID~\cite{puleva2025quid}, we evaluated the interaction energy
$E_{\mathrm{int}}=E_{AB}-E_A-E_B$, keeping each monomer in its dimer
geometry. We report the absolute deviation from the reference interaction
energy for each complex and the mean over complexes.

\subsection{OMol-4M application benchmark}\label{sec:si:omol_application}
We trained \soformer-S, \soformer-M and \soformer-XL for 80 epochs
(Table~\ref{tab:omol4m_application_hyperparameters}) with a linear
warm-up from $3\times10^{-4}$ to $1.5\times10^{-3}$ over 0.01 epochs
followed by cosine decay to $1.5\times10^{-5}$.
We evaluated all three models on all 2,762,021 validation structures and the
separate set of 27,697 neutral organic structures. For the released \arch{MACE}-OMOL-0 XL checkpoint trained on the 4M subset~\cite{maceomol4m},
we used the full neutral set and a stratified 5\% sample of the validation
set, excluding two unsupported neon-containing structures. For \arch{eSEN}~\cite{fu2025learning}, we used the 4M validation errors reported in Table~13 of Levine \textit{et al.}~\cite{levine2025open}.

In contrast to the scaling experiment, the application benchmark reports
energy MAE per structure. For each arrow in Fig.~\ref{fig:omol4m},
we interpolated log inference time as a linear function of log MAE between
\soformer-M and \soformer-XL, using their unrounded errors. At the energy
MAE of \arch{eSEN}-md-d ($1.78\,\mathrm{kcal\,mol^{-1}}$), the interpolated
energy evaluation time was $6.74\,\mu\mathrm{s}$ per atom, compared with
$130.98\,\mu\mathrm{s}$ for \arch{eSEN}-md-d. At the force-component MAE of
\arch{eSEN}-sm-cons ($0.26\,\mathrm{kcal\,mol^{-1}}\,\text{\AA}^{-1}$), the
interpolated force evaluation time was $8.66\,\mu\mathrm{s}$ per atom, compared
with $113.86\,\mu\mathrm{s}$ for \arch{eSEN}-sm-cons. We divided the measured
\arch{eSEN} times by the corresponding interpolated times to obtain the speedups.
The same interpolation at the force MAE of \arch{eSEN}-sm-d gave a threefold speedup.

\subsection{SPICE}\label{sec:si:spice}

We trained \soformer-S, -M, -L and -LES and \sokrates on the charge-neutral
\arch{MACE-OFF} subset of SPICE1~\cite{eastman2023spice,Kovcs2025}
(Table~\ref{tab:spice_hyperparameters}). The reference calculations used
$\omega$B97M-D3(BJ)/def2-TZVPPD~\cite{mardirossian2016wb97mv,najibi2018nonlocal,rappoport2010property,weigend2005balanced}.
We used cosine learning-rate decay from $10^{-3}$ to $10^{-5}$.
For \soformer-L we switched to a constant learning rate of $10^{-4}$ and
raised $\lambda_E$ from 0.01 to 0.10 after 110 epochs. We increased
$\lambda_E$ to 0.30 after 150 epochs for \soformer-LES and to 0.10
after 200 epochs for \sokrates. Each model retained its initial
force weight throughout training.

\begin{figure}[htbp]
    \centering
    \includegraphics[width=\linewidth]{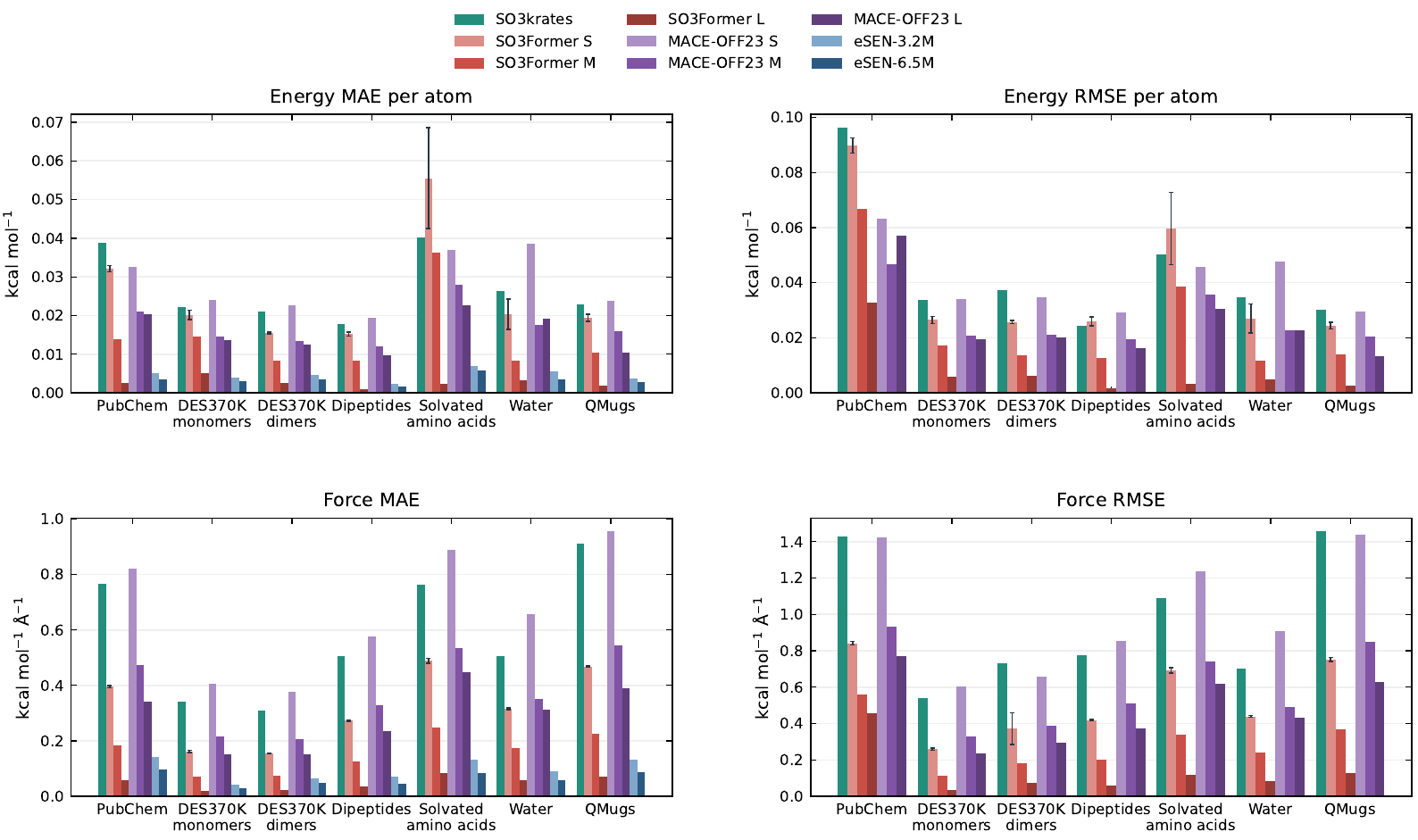}
    \caption{Energy and force MAE and RMSE by SPICE test subset for the
    models in Tables~\ref{tab:spice} and~\ref{tab:spice-rmse}. For \soformer-S, bars show the mean and
    whiskers the sample standard deviation across five training runs. \arch{eSEN} appears only in the MAE panels
    because published RMSEs are unavailable.}
    \label{fig:spice_subset_errors}
\end{figure}

We averaged the seven test-subset MAEs with equal weight. For \soformer-S,
we calculated each error separately for five independent training runs and
then averaged the resulting errors. For the short-range
models, Fig.~\ref{fig:spice_subset_errors} and Tables~\ref{tab:spice} and~\ref{tab:spice-rmse} give
the individual errors, including published results for \arch{MACE-OFF23}
and \arch{eSEN}~\cite{Kovcs2025,fu2025learning}.
For \arch{MACELES-OFF} in Fig.~\ref{fig:spice_results}a, we averaged the
seven test-subset force MAEs reported in Table~3 of Kim \textit{et al.}~\cite{kim2025les}.

Following Kim \textit{et al.}~\cite{kim2025les}, we excluded 13 of the
34,093 PubChem configurations when scoring \soformer{} (including LES) and
\sokrates. We selected the configurations with the largest sums of squared
force-component errors over all atoms, using the \texttt{MACE\_forces}
predictions supplied with the \arch{MACE-OFF23} test set~\cite{moore2024maceoff23data}.
The evaluation code lists the excluded frames in dataset order.
Ranking the errors separately for each released \arch{MACE-OFF23} model
(S, M and L) and \arch{MACELES-OFF} yielded the same 13 configurations.

\clearpage

\section{Inference time and GPU memory}\label{sec:si:timing}
For the main-text benchmarks we replicated a periodic 1,185-atom water
box eight times (9,480 atoms), except in Fig.~\ref{fig:omol4m}b, where
we used six replicas (7,110 atoms) for every model because force evaluation
with \arch{eSEN}-sm-cons exceeded GPU memory at 9,480 atoms. We used one
NVIDIA H200 NVL GPU, JAX 0.9.2, single precision and the highest JAX
matrix-multiplication precision. We evaluated radial filters without spline
interpolation. We precomputed neighbor lists and transferred the graph to
the GPU before timing. After compilation and five warm-up calls, we timed
ten batches of five calls, synchronizing after every call. We report the
median batch time divided by five and by the number of physical atoms,
excluding padding. Horizontal timing bars in Figs.~\ref{fig:dynamic_scaling}
and~\ref{fig:omol4m} show one sample standard deviation across batches.
The separate atom-wise ablation in
Fig.~\ref{fig:omol_nodewise_blocks} uses mean timings on 9,480 atoms.

\begin{figure}[H]
    \centering
    \includegraphics[width=\linewidth]{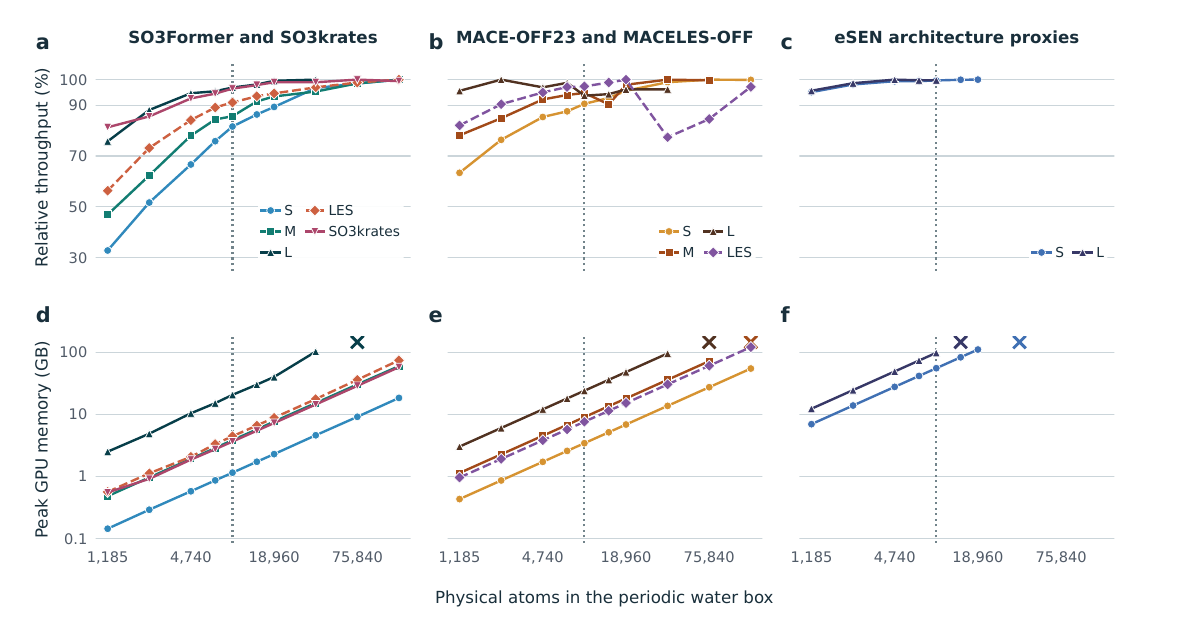}
    \caption{\textbf{System-size dependence of SPICE inference.}
    \textbf{a--c}, Throughput relative to each model's highest measured throughput.
    \textbf{d--f}, Peak GPU memory. Dotted lines mark 9,480 atoms
    (Fig.~\ref{fig:spice_results}a). We tested up to 151,680 atoms or until
    the first GPU allocation failure (crosses).}
    \label{fig:spice_cost}
\end{figure}

\begin{figure}[H]
    \centering
    \includegraphics[width=\linewidth]{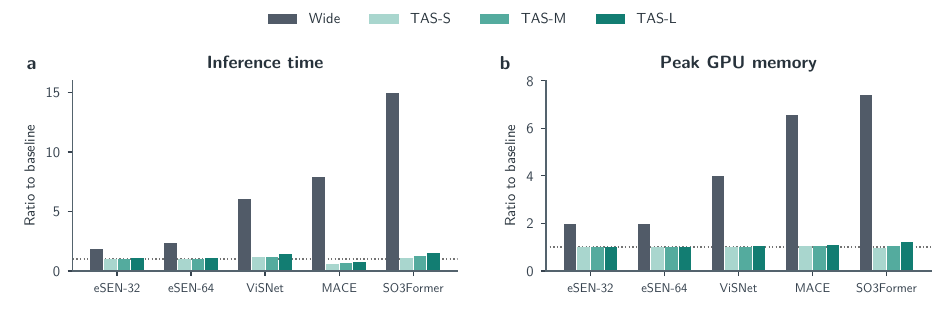}
    \caption{\textbf{Cost of increasing model capacity on OMol-4M.}
    \textbf{a}, Inference time and \textbf{b}, peak memory relative to the
    native baseline. Wide doubles the \arch{eSEN} width from 32 to 64 or
    64 to 128 channels. TAS retains the baseline width.}
    \label{fig:tas_cost}
\end{figure}

We ran each model and system size in a fresh process. Peak GPU memory
is the maximum number of bytes in use reported by the JAX device allocator
over the process lifetime, including setup and warm-up, in decimal GB.
We set the allocator memory fraction to 90\%. Figures~\ref{fig:spice_cost}
and~\ref{fig:tas_cost} and Tables~\ref{tab:spice_cost} and~\ref{tab:tas_cost}
report the system-size dependence and the cost of scaling each architecture.

For Fig.~\ref{fig:dynamic_scaling}b, we timed all 24 configurations on
the same graph (5\,\AA{} cutoff, 487,792 directed edges), using fused
convolutions for \arch{MACE}. We divided the measured time of the widest
native model by the TAS inference time at the same force MAE. We obtained
the latter by linear interpolation between the two adjacent TAS models
in log time and log MAE, as plotted, without extrapolation. For
\arch{eSEN} we used the 64-channel TAS series. For the \arch{SO3LR}
comparison in Fig.~\ref{fig:dynamic_scaling}c, we included the long-range
terms with a 12\,\AA{} real-space cutoff and used a 4.5\,\AA{} message
cutoff. MP-L used fused cuEquivariance kernels for first-order messages.

Figure~\ref{fig:omol4m}a reports forward passes returning only energy.
For force evaluation we returned both energy and forces, differentiating
the energy for conservative models.
For published \arch{eSEN} baselines we timed randomly initialized JAX
implementations of the corresponding architectures. In the OMol-4M
application benchmark, all three \arch{eSEN} variants used a 6\,\AA{}
cutoff. For both timing tasks we applied the released direct-force models'
\texttt{max\_neighbors} setting of 30 using FAIRChem 2.2's non-strict
selection, which allows additional neighbors at nearly equal distances.
This yielded 294,088 directed edges for energy and 220,566 for energy
and forces. For \arch{eSEN}-sm-cons, the full graphs (833,664 and 625,248
directed edges, respectively) were within the checkpoint limit of 300
neighbors per atom. The direct-force variants predict energy and Cartesian
forces in one forward pass. \soformer-S and -M use a 5\,\AA{} cutoff
(487,792 and 365,844 edges for the two tasks), whereas \soformer-XL and
\arch{MACE}-OMOL-0 XL use the full 6\,\AA{} graphs.

For \soformer-LES and \arch{MACELES-OFF}, the errors in
Fig.~\ref{fig:spice_results}a refer to the full models, whereas the
timings cover only their short-range backbones. At fixed system size,
number of charge channels and numerical settings, the cost of particle--mesh
Ewald (PME) summation~\cite{loche2025longrange} is independent of the neural
backbone. It varies with system size and mesh resolution, so the backbone
timings alone do not determine the speedup for a full LES evaluation.

\clearpage
\begin{table}[H]
    \centering\small
    \caption{SPICE energy and force inference. The lowest median time per atom
    occurs at $N_{\rm best}$; $N_{\rm max}$ is the largest successful size.
    We timed only the short-range backbones for LES and used randomly
    initialized weights for \arch{eSEN}.}
    \label{tab:spice_cost}
    \begin{tabular*}{\linewidth}{@{\extracolsep{\fill}}lrrrrrr@{}}
\toprule
& & \multicolumn{2}{c}{9,480 atoms} & \multicolumn{3}{c}{Size sweep}\\
\cmidrule(lr){3-4}\cmidrule(lr){5-7}
Model & Cutoff (\AA) & $\mu$s/atom & GB & Best $\mu$s/atom & $N_{\rm best}$ & $N_{\rm max}$\\
\midrule
\soformer-S & 5.0 & 0.820 & 1.15 & 0.669 & 151,680 & 151,680 \\
\soformer-M & 5.0 & 2.406 & 3.86 & 2.060 & 151,680 & 151,680 \\
\soformer-L & 5.0 & 17.254 & 20.70 & 16.719 & 37,920 & 37,920 \\
\soformer-LES & 6.0 & 2.679 & 4.45 & 2.439 & 151,680 & 151,680 \\
\sokrates & 5.0 & 3.118 & 3.66 & 3.008 & 75,840 & 151,680 \\
\midrule
MACE-OFF23 S & 4.5 & 1.438 & 3.44 & 1.301 & 75,840 & 151,680 \\
MACE-OFF23 M & 5.0 & 4.102 & 9.05 & 3.887 & 37,920 & 75,840 \\
MACE-OFF23 L & 5.0 & 13.432 & 24.12 & 12.587 & 2,370 & 37,920 \\
MACELES-OFF & 4.5 & 4.819 & 7.63 & 4.691 & 18,960 & 151,680 \\
\midrule
eSEN S & 5.0 & 34.942 & 55.66 & 34.830 & 18,960 & 18,960 \\
eSEN L & 5.0 & 67.232 & 98.66 & 67.081 & 4,740 & 9,480 \\
\bottomrule
\end{tabular*}

\end{table}
\clearpage
\begin{table}[H]
    \centering\small
    \caption{OMol-4M validation force MAE (meV/\AA{} per component),
    inference time and peak GPU memory for Fig.~\ref{fig:dynamic_scaling}b.}
    \label{tab:tas_cost}
    \begin{tabular*}{\linewidth}{@{\extracolsep{\fill}}llrrrr@{}}
\toprule
Backbone & Update & Parameters & Force MAE & $\mu$s/atom & Peak (GB) \\
\midrule
eSEN-32 & Native & 217\,185 & 33.34 & 7.950 & 14.28 \\
 & TAS-S & 292\,833 & 29.51 & 8.092 & 14.42 \\
 & TAS-M & 688\,033 & 25.50 & 8.185 & 14.49 \\
 & TAS-L & 1\,863\,329 & 22.84 & 8.438 & 14.60 \\
\addlinespace[3pt]
eSEN-64 & Native & 833\,729 & 24.80 & 14.785 & 28.07 \\
 & TAS-S & 996\,801 & 22.45 & 15.062 & 28.32 \\
 & TAS-M & 1\,823\,425 & 20.28 & 15.162 & 28.41 \\
 & TAS-L & 4\,484\,161 & 18.45 & 15.493 & 28.60 \\
 & Wide & 3\,264\,897 & 20.00 & 35.244 & 55.64 \\
\addlinespace[3pt]
ViSNet & Native & 249\,474 & 47.90 & 3.390 & 11.15 \\
 & TAS-S & 532\,098 & 30.96 & 3.880 & 11.27 \\
 & TAS-M & 1\,772\,034 & 25.06 & 4.104 & 11.37 \\
 & TAS-L & 5\,763\,138 & 21.53 & 4.724 & 11.71 \\
 & Wide & 3\,713\,538 & 29.80 & 20.510 & 44.71 \\
\addlinespace[3pt]
MACE & Native & 399\,810 & 58.71 & 2.844 & 4.17 \\
 & TAS-S & 236\,450 & 46.84 & 1.757 & 4.30 \\
 & TAS-M & 761\,122 & 36.62 & 1.862 & 4.39 \\
 & TAS-L & 2\,365\,346 & 31.59 & 2.171 & 4.55 \\
 & Wide & 5\,304\,738 & 34.03 & 22.420 & 27.33 \\
\addlinespace[3pt]
SO3Former & Native & 745\,736 & 37.17 & 1.788 & 3.36 \\
 & TAS-S & 625\,736 & 30.02 & 1.933 & 3.19 \\
 & TAS-M & 1\,191\,944 & 25.18 & 2.191 & 3.50 \\
 & TAS-L & 3\,484\,424 & 21.25 & 2.663 & 4.13 \\
 & Wide & 81\,601\,912 & 21.67 & 26.716 & 24.82 \\
\bottomrule
\end{tabular*}

\end{table}
\clearpage

\section{Molecular dynamics simulations}\label{sec:si:md}

\subsection{Bulk water}\label{sec:si:water}

We simulated liquid water at 1~bar and at five temperatures (273.15, 277.15, 298.15, 313.15 and 333.15~K) to obtain the water properties in Fig.~\ref{fig:spice_results}b--d. Each periodic cell contained 395 water molecules. We ran a separate trajectory at each temperature for each of the five \soformer-S models. For each model, we computed all observables from the same set of trajectories. At each temperature, we equilibrated the system at fixed volume and then sampled at constant pressure using Nos\'e--Hoover chains in JAX-MD~\cite{jaxmd2020,Martyna1992}. Table~\ref{tab:mdparam} gives the trajectory lengths and sampling intervals for water and the organic liquids.

\begin{table}[htbp]
    \centering\footnotesize
    \caption{Sampling protocols for bulk water and the organic liquids. The discarded interval is measured from the start of constant-pressure production.}
    \label{tab:mdparam}
    \begin{tabular}{lrrrrrr}
    \toprule
    & \makecell[r]{Time step\\(fs)} & \makecell[r]{Thermalization\\(ps)}
    & \makecell[r]{Production\\(ps)} & \makecell[r]{Discarded\\(ps)}
    & \makecell[r]{Save interval\\(fs)} & \makecell[r]{Analysis blocks\\(ps)} \\
    \midrule
    Water          & 0.5 & 0.5 & 1,100 & 100 & 50  & $4\times250$ \\
    Organic liquids & 1  & 5   &   300 & 200 & 100 & $4\times25$ \\
    \bottomrule
\end{tabular}

\end{table}

We calculated the density as the time average of the cell mass divided by the instantaneous cell volume. At 298.15~K, we also computed the oxygen--oxygen radial distribution function from configurations spaced 1~ps apart. We binned minimum-image pair distances in 250 shells between 0 and 8~\AA{} and normalized the counts in each frame by the expected counts for a uniform distribution in the same cell.

We digitized the experimental water densities from Fig.~7 of Kovács \textit{et al.}~\cite{Kovcs2025}. For the experimental oxygen--oxygen RDF, we digitized the 295~K curve from Fig.~12 of Reddy \textit{et al.}~\cite{reddy2016mbpol}, who compiled X-ray diffraction data from Skinner \textit{et al.}~\cite{skinner2014structure,skinner2013benchmark}.
For \arch{MACELES-OFF}, we digitized the densities from Fig.~7 of Kim \textit{et al.}~\cite{kim2025les}.
The published density isobar was obtained at 1~atm at 275, 295, 315, and 336~K.

For self-diffusion, we reconstructed continuous molecular center-of-mass trajectories by accumulating minimum-image displacements in the fluctuating cell and subtracted the collective translation of the water molecules. We averaged the mean-square displacement over molecules and time origins and obtained the uncorrected periodic-cell diffusion coefficient from one sixth of its slope over lag times of 20--100~ps. To estimate the infinite-system limit, we applied the Yeh--Hummer finite-size correction~\cite{yeh2004diffusion} to the same fits using the instantaneous orthorhombic cell dimensions and the viscosity of water at each temperature and 1~bar from the NIST Chemistry WebBook~\cite{nistfluid}. Because the correction scales inversely with viscosity, using experimental rather than model-specific viscosities may lead us to overestimate or underestimate the correction.

Tables~\ref{tab:water-density} and~\ref{tab:water-diffusion} report the simulated densities and self-diffusion coefficients, respectively. For \soformer-S we report the mean and sample standard deviation of each water observable across the five models, pointwise in temperature or distance. For \soformer-M and \soformer-LES the density uncertainties are sample standard deviations across four 250~ps blocks. For \soformer-M we estimated diffusion from the full 1~ns analysis window and repeated the fit and finite-size correction separately in each 250~ps block to obtain the sample standard deviations. Figure~\ref{fig:spice_results}b shows uncertainties only for the corrected estimates. Experimental diffusion values are taken from the compilation of Reddy \textit{et al.}~\cite{reddy2016mbpol}.

\subsection{Molecular liquids}\label{sec:si:organic-liquids}

We used \soformer-LES to simulate the 39 pure organic liquids in the benchmark of Kim \textit{et al.}~\cite{kim2025les} at 298.15~K and 1.01325~bar (Fig.~\ref{fig:spice_results}e,f).  For each compound, we packed 64 molecules into a periodic cell using Packmol~\cite{martinez2009packmol}. After energy minimization and fixed-volume thermalization, we sampled the liquid at constant temperature and isotropic pressure with Nos\'e--Hoover thermostat and barostat relaxation times of 50 and 500~fs, respectively. We averaged the instantaneous mass density over the final 100~ps of production.

For each compound we ran three independent trajectories of an isolated molecule at 298.15~K, using a Langevin thermostat with a friction coefficient of $5~\mathrm{ps}^{-1}$ and the same time step, equilibration, production and sampling intervals as for the liquid. We averaged the gas-phase potential energy over the final 100~ps of each trajectory and then across the three trajectories. We initialized morpholine in the chair conformation in both phases because conversion from the twist-boat was incomplete over 300~ps. We calculated the molar enthalpy of vaporization as
\begin{equation}
    \Delta H_{\mathrm{vap}} =
    \langle u_{\mathrm{gas}}\rangle - \langle u_{\mathrm{liq}}\rangle
    + RT - p\langle v_{\mathrm{liq}}\rangle ,
\end{equation}
where $u$ denotes molar potential energy, $v_{\mathrm{liq}}$ the liquid molar volume and $RT$ the ideal-gas pressure--volume contribution. Table~\ref{tab:liquid_densities} gives the individual predictions and the errors across compounds for both observables.

\subsection{Pressure-driven water transport through aquaporin}\label{sec:si:aqp}

We used CHARMM-GUI Membrane Builder~\cite{jo2008charmmgui,jo2007membranebuilder} to build the membrane system from the crystal structure of bovine aquaporin-1 (PDB 1J4N)~\cite{sui2001aqp1}. The tetramer, 183 POPE lipids (1-palmitoyl-2-oleoyl phosphatidylethanolamine) and 15,535 water molecules comprised 84,552 atoms. From the equilibrated system, we ran 5~ns trajectories in each direction of the applied pressure gradient with each force field.

For the classical simulations in OpenMM~\cite{eastman2024openmm8}, we described
the protein with CHARMM36m~\cite{huang2017charmm36m}, the POPE lipids with
CHARMM36~\cite{klauda2010lipids} and water with CHARMM-modified
TIP3P~\cite{jorgensen1983tip3p,mackerell1998charmm} without geometric constraints.
We evaluated long-range electrostatics by particle--mesh Ewald summation~\cite{essmann1995pme}.
For the machine-learned simulations in JAX-MD~\cite{jaxmd2020}, we used the
short-range \soformer-S model trained on the SPICE subset used for \arch{MACE-OFF}
with seed~0 (model~1 in Tables~\ref{tab:water-density} and~\ref{tab:water-diffusion}). We held
the cell fixed, maintained 303.15~K with a Langevin thermostat (friction
coefficient $1~\mathrm{ps}^{-1}$), integrated with a 1~fs step and saved
configurations every 1~ps.

Following Zhu \textit{et al.}~\cite{zhu2004theory}, we applied a force $F_z=\pm3.68~\mathrm{pN}$ ($\pm0.0530\,\mathrm{kcal\,mol^{-1}}\,\text{\AA}^{-1}$) along the membrane normal to each water oxygen within 4~\AA{} of either periodic $z$ boundary. Both force fields used the same harmonic restraints about the initial coordinates: along $z$ for protein C$\alpha$ atoms and along all three axes for lipid phosphorus atoms, with force constants of $0.12$ and $0.8~\mathrm{kcal\,mol^{-1}}\,\text{\AA}^{-2}$, respectively. Similar to Zhu \textit{et al.}, we also applied a harmonic restraint to the distance between the NH1 nitrogen and backbone oxygen of Arg197 only when it exceeded 3.2~\AA{}, with a force constant of $20~\mathrm{kcal\,mol^{-1}}\,\text{\AA}^{-2}$.

\begin{figure}[p]
    \centering
    \includegraphics[width=\linewidth]{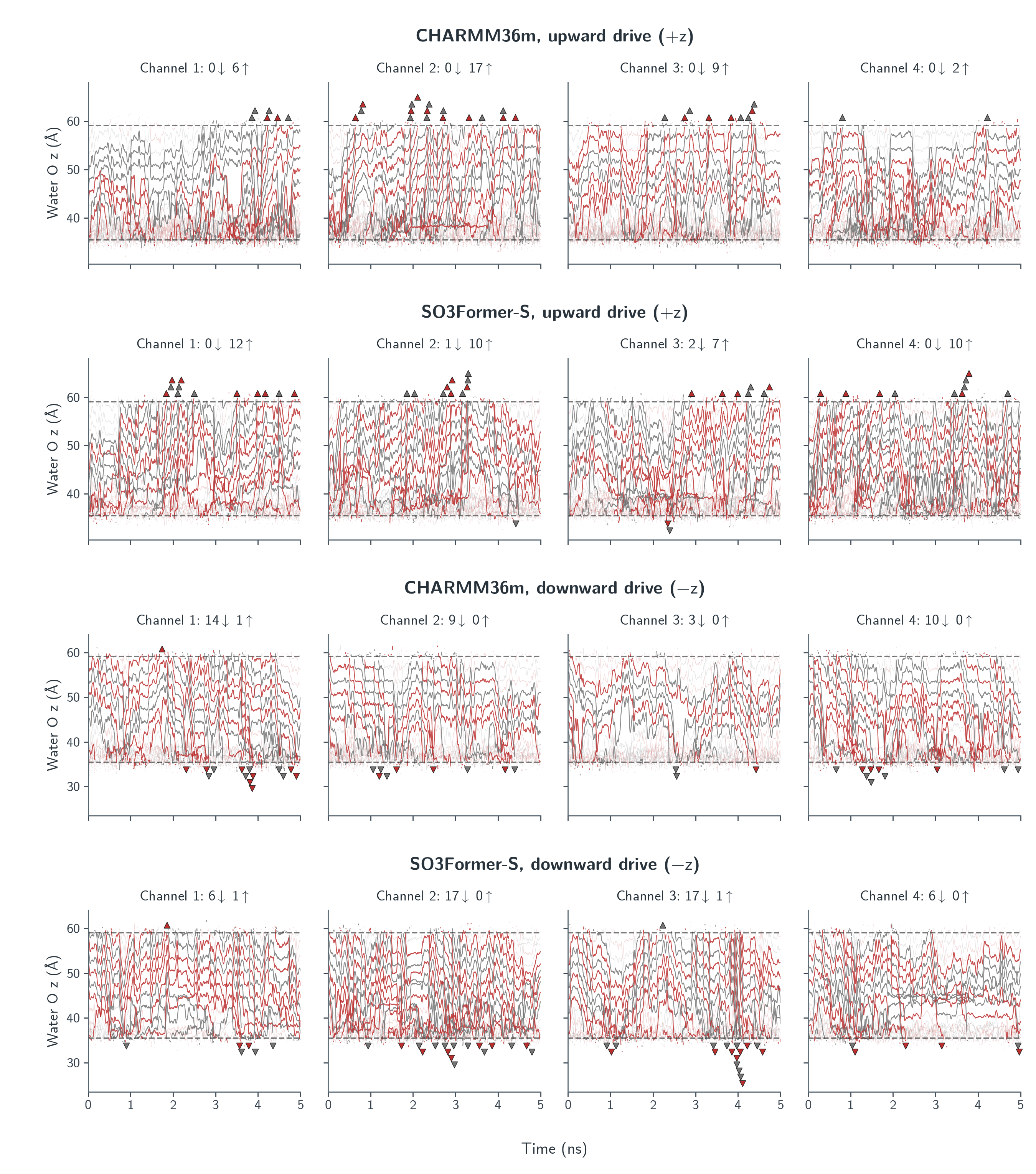}
    \caption{Water oxygen positions along the membrane normal in the four 5~ns production trajectories. The top two rows show upward drive ($+z$) and the bottom two downward drive ($-z$), with CHARMM36m followed by \soformer-S in each pair. Columns correspond to individual pores. Traces use a 31-frame moving average. Gray and red alternate between water molecules. Dashed lines bound the central quarter of the cell. Triangles mark the times and directions of complete passages; closely spaced markers are stacked for visibility.}
    \label{fig:channel_z}
\end{figure}

\paragraph{Pore hydration and water orientation.}
We located the four pore axes from peaks in the lateral water occupancy
in the downward-driven CHARMM36m simulation and used these fixed axes
for both force fields and pressure directions.
For each of the four pores, we selected water oxygens within a cylinder of radius 4~\AA{} centered on the pore axis and divided the cylinder into 0.5~\AA{} bins along $z$. The axial number density in Fig.~\ref{fig:aquaporin}b is the mean oxygen count per bin divided by its width. For the orientation profile in Fig.~\ref{fig:aquaporin}c, we defined $\theta$ as the angle between the positive $z$ axis and the vector from the oxygen toward the midpoint of its two hydrogens. We averaged $\cos\theta$ over the waters in each occupied bin and then over time and the four pores. Shading in both profiles gives the sample standard deviation across pores. Figure~\ref{fig:channel_z} shows individual water trajectories for both force fields and both pressure directions used in Fig.~\ref{fig:aquaporin}.

\subsubsection{Water crossings and single-channel permeability}\label{sec:permeability-estimate}
We counted a complete passage when a water oxygen entered the central quarter of the cell ($0.375L_z$ to $0.625L_z$, where $L_z$ is the cell height) from one side and exited on the other through a pore, using an 8~\AA{} radius around each pore axis. Figure~\ref{fig:aquaporin}d highlights one passage from 330 to 907~ps under downward drive.

For Fig.~\ref{fig:aquaporin}e, we counted passages in either direction and summed the cumulative counts across all four pores and both runs at equal elapsed times. The downward and upward drives yielded 48 and 42 passages for \soformer-S and 37 and 34 for CHARMM36m, respectively. The slopes of the summed counts from 1.5 to 5~ns were $23.1\pm2.6$ and $16.6\pm2.2~\mathrm{ns}^{-1}$, respectively. For $N$ passages across both runs in this interval, the Poisson counting uncertainty is $\sqrt{N}/(3.5~\mathrm{ns})$.

For single-channel osmotic permeability, we measured net flux inside the pore during the final 4~ns of each trajectory. We counted upward crossings as positive and downward crossings as negative at $z=0.46L_z$ and $0.54L_z$. We linearly interpolated the lateral position at each crossing using minimum-image displacements and retained crossings within 4~\AA{} of a pore axis. Averaging the net counts over the two planes and four pores and dividing by the observation time and Avogadro's constant gives the molar flow rate per channel, $j_W$. The signed pressure difference was $\Delta P=F_z\langle N_{\mathrm{layer}}\rangle/A$, where $A$ is the membrane area and $\langle N_{\mathrm{layer}}\rangle$ is the mean number of water oxygens in the driven layer during the same interval. The two drives produced pressure differences of approximately $\pm99.5$~MPa. From the slope between them we obtained
\begin{equation}
    p_f=RT\frac{j_W^{(+)}-j_W^{(-)}}{\Delta P^{(+)}-\Delta P^{(-)}} .
\end{equation}
In units of $10^{-14}~\mathrm{cm^3\,s^{-1}}$ per pore, the resulting permeabilities were 10.64 for \soformer-S and 9.21 for CHARMM36m. We evaluated the same slope separately for each pore and calculated the sample standard deviation of the four estimates. The individual points in Fig.~\ref{fig:aquaporin}f give $RTj_W/\Delta P$ for each direction. As a sensitivity check, using signed complete passages over the same 4~ns instead of inner-plane crossings gave 9.86 and 8.42, respectively, in the same units.

\subsubsection{Water penetration and force uncertainty at the lipid--water interface}\label{sec:bilayer-entry}
We counted distinct water molecules that reached the bilayer midplane after entering from outside the two leaflets. We defined the midplane as the midpoint between the mean phosphorus heights of the two leaflets in each frame and excluded excursions that came within 8~\AA{} of any pore axis between the leaflets. With \soformer-S, one water molecule reached the midplane under upward drive and six under downward drive. Three of these seven molecules crossed the entire bilayer, one under upward drive and two under downward drive. No water molecule met the midplane criterion in either CHARMM36m trajectory.

\begin{figure}[htbp]
    \centering
    \includegraphics[width=\linewidth]{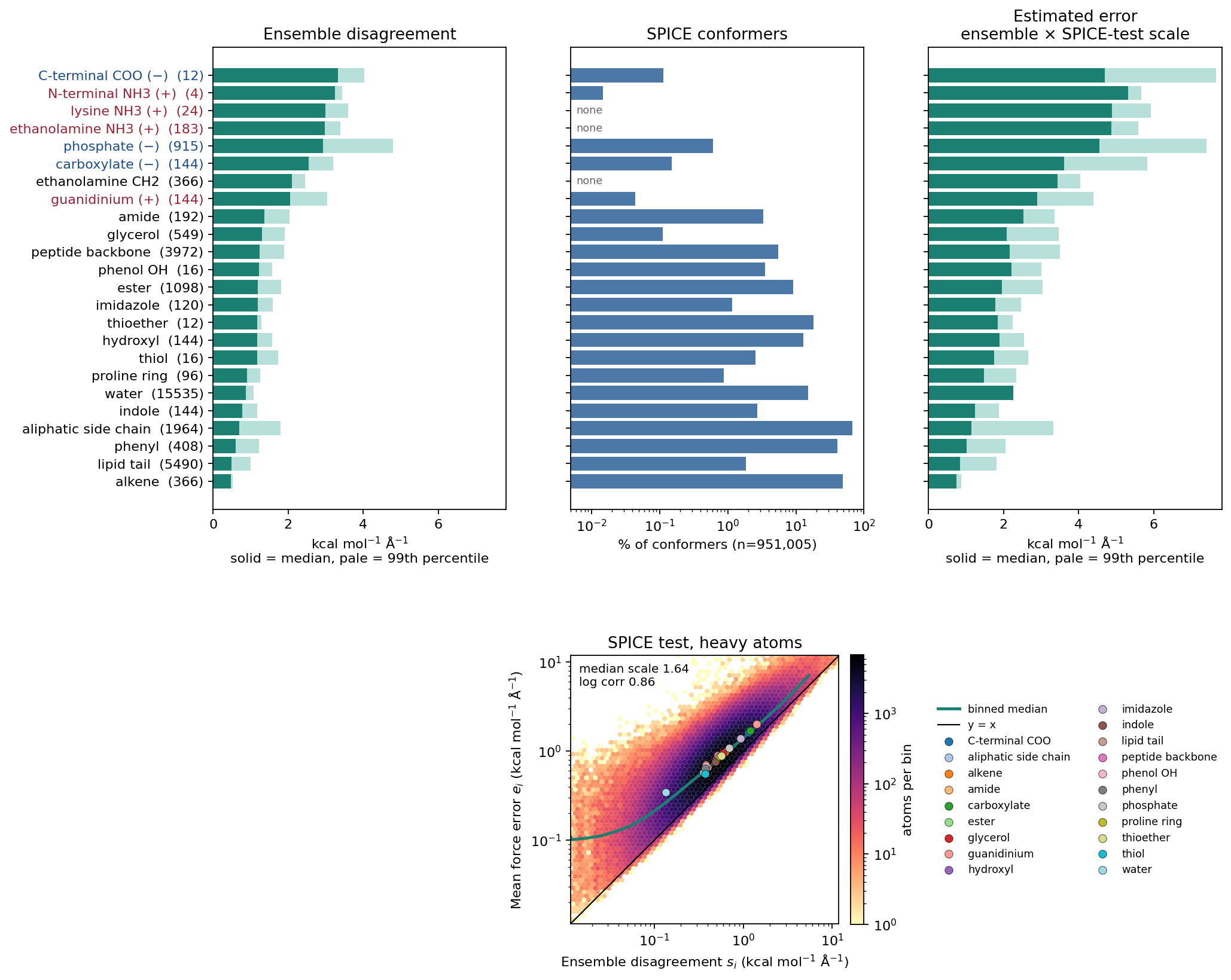}
    \caption{Force disagreement and its relation to reference error. The upper panels show the distribution of time-averaged disagreement across membrane heavy atoms (left), the fraction of SPICE conformers containing each group (center) and the membrane estimates after calibration on the SPICE test set (right). Dark and pale bars give the median and 99th percentile. The lower panel compares disagreement and reference error for individual SPICE test-set atoms. The curve gives the median error in each disagreement bin and the colored points give group medians.}
    \label{fig:ensemble_analysis}
\end{figure}

SPICE contains no intact lipids. To assess how well the training data represent
the lipid--water interface, we compared the frequency of chemical groups in
SPICE with the disagreement among five independently trained \soformer-S
models. We evaluated the models on 100 evenly
spaced snapshots of the downward-driven \soformer-S trajectory. For each snapshot we measured
the disagreement in the force on atom $i$ as
\begin{equation}
 s_i=\left(\frac{1}{5}\sum_{a=1}^5
 \lVert\mathbf F_i^{(a)}-\overline{\mathbf F}_i\rVert_2^2\right)^{1/2},
 \qquad \overline{\mathbf F}_i=\frac{1}{5}\sum_{a=1}^5\mathbf F_i^{(a)}.
\end{equation}
We averaged $s_i$ over snapshots for each heavy atom, grouped atoms by
chemical environment and calculated the median and 99th percentile within
each group (Fig.~\ref{fig:ensemble_analysis}). Of the 951,005 SPICE training
conformers, only 0.61\% contained a phosphate group, and none contained the
protonated ethanolamine motif ($\mathrm{{-}O{-}CH_2{-}CH_2{-}NH_3^+}$)
found in POPE headgroups. Median force disagreement
was $2.92$ and $2.98~\mathrm{kcal\,mol^{-1}}\,\text{\AA}^{-1}$ for these
two headgroup environments, respectively, compared with $0.88$ for water
oxygens and $0.50$ for lipid-tail carbons in the same units.

We calibrated disagreement against electronic-structure reference forces
on all 50,195 SPICE test structures. For each heavy atom we computed the mean
force error across the five models,
$e_i=\frac{1}{5}\sum_{a=1}^5\lVert\mathbf F_i^{(a)}-\mathbf F_i^{\mathrm{DFT}}\rVert_2$.
The Pearson correlation between $\log e_i$ and $\log s_i$ was 0.856.
For each chemical group and percentile, we multiplied the membrane
disagreement by the ratio of the corresponding SPICE error and disagreement
percentiles. We used pooled heavy-atom statistics for groups with fewer
than 30 observations. We emphasize that this analysis assumes that the calibration transfers
from SPICE to the membrane and systematic biases shared by all five models cannot be uncovered this way.

\begin{figure}[p]
    \centering
    \includegraphics[width=\linewidth,height=.84\textheight,keepaspectratio]{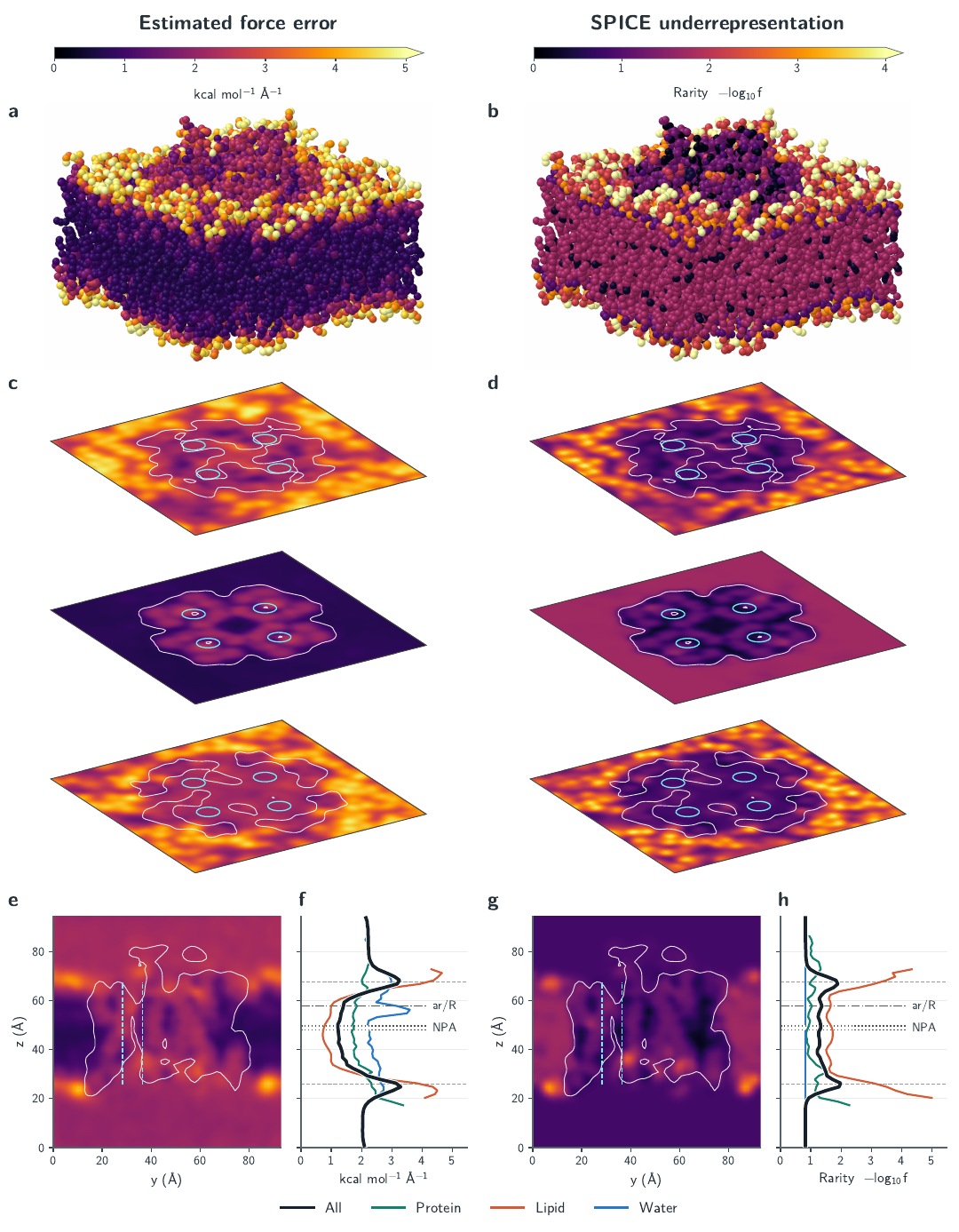}
    \caption{\textbf{Estimated force error and SPICE underrepresentation in AQP1.}
    \textbf{a,b}, Initial heavy-atom positions colored by time-averaged estimated error and chemical-group rarity, respectively. Water is omitted.
    \textbf{c,d}, Spatial averages including water at the upper leaflet, bilayer midplane and lower leaflet, separated vertically for clarity.
    \textbf{e,g}, Sections through one pore. White contours mark 50\% protein occupancy; cyan guides mark the pores.
    \textbf{f,h}, Profiles across the full cell. The dark line includes all heavy atoms; dashed lines mark the mean leaflet phosphorus positions.}
    \label{fig:aqp_spatial}
\end{figure}

For the spatial comparison (Fig.~\ref{fig:aqp_spatial}), we multiplied $s_i$
at each snapshot by the median-based scale for the atom's chemical group.
We defined group rarity as $-\log_{10} f$, where $f$ is the fraction of
$N_\text{train}=$ 951,005 SPICE training conformers containing the group. We assigned unseen
groups a frequency of $1/N_\text{train}$.
For each spatial map, we accumulated heavy-atom counts and sums of the
corresponding quantity on a periodic grid with approximately 1.5~\AA{} spacing.
We smoothed both with a Gaussian of standard deviation 1.6~\AA{} before
dividing the sum by the count. The axial profiles use unsmoothed slab
averages with at least 200 atom observations per plotted bin and series.

The estimated force errors peaked near the lipid headgroups in both
leaflets (Fig.~\ref{fig:aqp_spatial}f), where the chemical groups were also
poorly represented in SPICE (Fig.~\ref{fig:aqp_spatial}h). The elevated force
uncertainty near lipid headgroups suggests that inaccuracies in this region
could contribute to the observed difference in water penetration. However,
the present simulations do not establish which force field more accurately
describes bilayer permeability.

\clearpage

\section{Supplementary tables}\label{sec:si:tables}

In the hyperparameter tables, channel counts $F_\ell$ are listed by angular degree $\ell$. The TAS tensor-product width is the GTC width $D_{\mathrm{GTC}}$, and the conditioning width is the GSA width $D_{\mathrm{GSA}}$. Input and output ranks refer to $r_\ell^{\mathrm{in}}$ and $r_\ell^{\mathrm{out}}$, respectively.

\begin{table}[H]
    \centering\small
    \setlength{\tabcolsep}{3.5pt}
    \caption{Model and training hyperparameters for the 15 OMol-4M atom-wise ablation configurations.
        In block sequences, T denotes a gated tensor coupling (GTC) and G denotes
        geometric self-attention (GSA). TAS-sep uses a separate conditioning MLP
        for each angular degree, including the scalar channels, so it has no shared GSA width. GSA angular input and
        output ranks are equal and are listed in order of degree $\ell=1,2,3$.
        Dashes indicate settings that do not apply.}
    \label{tab:omol_nodewise_hyperparameters}
    \noindent\begin{tabularx}{\linewidth}{@{}Xcccccccc@{}}
\toprule
Configuration & Blocks & \shortstack{GTC\\width} & \shortstack{Pre-gate\\mixing} & \shortstack{GSA\\width} & \shortstack{Scalar\\blocks} & \shortstack{Scalar\\rank} & \shortstack{Angular\\ranks} & \shortstack{Params.\\(M)} \\
\midrule
Compact TAS & $T\!-\!G\!-\!T$ & 48 & Yes & 48 & 6 & 3 & 6/4/2 & 1.058 \\
TAS & $T\!-\!G\!-\!T$ & 48 & Yes & 112 & 6 & 6 & 12/8/4 & 1.891 \\
TAS & $T\!-\!G\!-\!T$ & 136 & Yes & 112 & 6 & 6 & 12/8/4 & 2.534 \\
TAS-sep & $T\!-\!G\!-\!T$ & 48 & Yes & -- & 16 & 8 & 12/8/4 & 2.438 \\
GSA & $G$ & -- & -- & 384 & 6 & 6 & 12/8/4 & 4.019 \\
GSA & $G$ & -- & -- & 512 & 6 & 6 & 12/8/4 & 5.117 \\
GSA & $G$ & -- & -- & 1024 & 6 & 6 & 12/8/4 & 9.510 \\
GTC & $T$ & 288 & Yes & -- & -- & -- & -- & 1.920 \\
GTC & $T$ & 384 & Yes & -- & -- & -- & -- & 2.972 \\
GTC & $T$ & 512 & Yes & -- & -- & -- & -- & 4.803 \\
GTC & $T$ & 544 & No & -- & -- & -- & -- & 1.787 \\
GTC & $T$ & 1024 & No & -- & -- & -- & -- & 4.462 \\
Two GTCs & $T\!-\!T$ & 136 & Yes & -- & -- & -- & -- & 1.224 \\
Two GTCs & $T\!-\!T$ & 196 & Yes & -- & -- & -- & -- & 1.929 \\
Two GTCs & $T\!-\!T$ & 256 & Yes & -- & -- & -- & -- & 2.850 \\
\bottomrule
\end{tabularx}
\par\smallskip
\noindent\begin{tabularx}{\linewidth}{@{}XlXl@{}}
\toprule
\multicolumn{4}{@{}l}{Shared model and training settings} \\
\midrule
Interaction layers & 3 & Radial basis functions & 32 \arch{PhysNet} \\
$\ell_{\max}$ & 3 & Edge message & $Y_{ij}^{(\ell)},\,x_j$ \\
Channels ($\ell=0,1,2,3$) & 96/24/16/8 & Batch size & 128 \\
Cutoff (\AA) & 5.0 & Epochs & 20 \\
Cutoff envelope & Cosine &  &  \\
\bottomrule
\end{tabularx}

\end{table}

\begin{table}[H]
    \centering\small
    \caption{\arch{eSEN} hyperparameters for OMol-4M TAS scaling.}
    \label{tab:omol_scaling_esen}
    \begin{tabular*}{\linewidth}{@{\extracolsep{\fill}}lrrr@{}}
\toprule
Interaction layers & \multicolumn{3}{r}{2} \\
$\ell_{\max}$ & \multicolumn{3}{r}{2} \\
Radial basis (5\,\AA{} cutoff) & \multicolumn{3}{r}{32 Gaussian} \\
Native update & \multicolumn{3}{r}{Spectral atom-wise} \\
Native widths & \multicolumn{3}{r}{32, 64, 128} \\
$m_{\max}$ & \multicolumn{3}{r}{2} \\
Sphere, hidden and edge widths & \multicolumn{3}{r}{Equal} \\
Training batch size & \multicolumn{3}{r}{128} \\
Evaluation epoch & \multicolumn{3}{r}{10} \\
\midrule
TAS configuration & S & M & L \\
\midrule
GTC hidden width & 16 & 32 & 64 \\
GSA conditioning width & 32 & 128 & 256 \\
Scalar input rank & 4 & 8 & 16 \\
Angular ranks & 4/4 & 8/8 & 16/16 \\
Scalar block size (eSEN-32) & 4 & 8 & 8 \\
Parameters (eSEN-32) & 292\,833 & 688\,033 & 1\,863\,329 \\
Scalar block size (eSEN-64) & 4 & 8 & 16 \\
Parameters (eSEN-64) & 996\,801 & 1\,823\,425 & 4\,484\,161 \\
\bottomrule
\end{tabular*}

\end{table}

\begin{table}[H]
    \centering\small
    \caption{\arch{ViSNet} hyperparameters for OMol-4M TAS scaling.}
    \label{tab:omol_scaling_visnet}
    \begin{tabular*}{\linewidth}{@{\extracolsep{\fill}}lrrr@{}}
\toprule
Interaction layers & \multicolumn{3}{r}{3} \\
$\ell_{\max}$ & \multicolumn{3}{r}{2} \\
Radial basis (5\,\AA{} cutoff) & \multicolumn{3}{r}{32 exponential-normal} \\
Native update & \multicolumn{3}{r}{Vector gating} \\
Native widths & \multicolumn{3}{r}{64, 256} \\
Attention heads & \multicolumn{3}{r}{8} \\
Training batch size & \multicolumn{3}{r}{128 (64 for wide)} \\
Evaluation epoch & \multicolumn{3}{r}{10} \\
\midrule
TAS configuration & S & M & L \\
\midrule
GTC hidden width & 16 & 32 & 64 \\
GSA conditioning width & 32 & 128 & 256 \\
Scalar input rank & 4 & 8 & 16 \\
Angular ranks & 4/4 & 8/8 & 16/16 \\
Scalar block size & 4 & 8 & 16 \\
Parameters & 532\,098 & 1\,772\,034 & 5\,763\,138 \\
\bottomrule
\end{tabular*}

\end{table}

\begin{table}[H]
    \centering\small
    \caption{\arch{MACE} hyperparameters for OMol-4M TAS scaling.}
    \label{tab:omol_scaling_mace}
    \begin{tabular*}{\linewidth}{@{\extracolsep{\fill}}lrrr@{}}
\toprule
Interaction layers & \multicolumn{3}{r}{2} \\
$\ell_{\max}$ & \multicolumn{3}{r}{3} \\
Radial basis (5\,\AA{} cutoff) & \multicolumn{3}{r}{8 Bessel} \\
Native update & \multicolumn{3}{r}{Correlation-3 product} \\
Native widths & \multicolumn{3}{r}{32, 256} \\
Residual skip & \multicolumn{3}{r}{Species-agnostic linear projection} \\
Training batch size & \multicolumn{3}{r}{64} \\
Evaluation epoch & \multicolumn{3}{r}{10} \\
\midrule
TAS configuration & S & M & L \\
\midrule
GTC hidden width & 16 & 32 & 64 \\
GSA conditioning width & 32 & 128 & 256 \\
Scalar input rank & 4 & 8 & 16 \\
Angular ranks & 4/4/4 & 8/8/8 & 16/16/16 \\
Scalar block size & 4 & 8 & 8 \\
Parameters & 236\,450 & 761\,122 & 2\,365\,346 \\
\bottomrule
\end{tabular*}

\end{table}

\begin{table}[H]
    \centering\small
    \caption{\soformer hyperparameters for OMol-4M TAS scaling.}
    \label{tab:omol_scaling_so3former}
    \begin{tabular*}{\linewidth}{@{\extracolsep{\fill}}lrrr@{}}
\toprule
Interaction layers & \multicolumn{3}{r}{3} \\
$\ell_{\max}$ & \multicolumn{3}{r}{3} \\
Radial basis (5\,\AA{} cutoff) & \multicolumn{3}{r}{32 \arch{PhysNet}} \\
Native update & \multicolumn{3}{r}{Spectral atom-wise} \\
Native widths & \multicolumn{3}{r}{96/24/16/8, 512/512/512/512} \\
Geometry shift widths ($\ell=1,2,3$) & \multicolumn{3}{r}{2/2/2} \\
Edge message & \multicolumn{3}{r}{$Y_{ij}^{(\ell)},\,x_j$} \\
Training batch size & \multicolumn{3}{r}{128} \\
Evaluation epoch & \multicolumn{3}{r}{10} \\
\midrule
TAS configuration & S & M & L \\
\midrule
GTC hidden width & 24 & 48 & 96 \\
GSA conditioning width & 32 & 128 & 256 \\
Scalar input rank & 2 & 4 & 6 \\
Angular ranks & 2/2/2 & 4/4/4 & 12/8/4 \\
Scalar block size & 2 & 4 & 16 \\
Parameters & 625\,736 & 1\,191\,944 & 3\,484\,424 \\
\bottomrule
\end{tabular*}

\end{table}

\begin{table}[H]
    \centering\small
    \caption{Model and training hyperparameters for \arch{SO3LR} small-to-large
    transfer. Channel counts are listed in order of angular degree. TAS
    widths are listed as $D_{\mathrm{GTC}}$ and $D_{\mathrm{GSA}}$, in that order.
    These do not apply to the static variants.}
    \label{tab:so3lr_s2l_hyperparameters}
    \begin{tabularx}{\linewidth}{@{}l>{\centering\arraybackslash}Xccr@{}}
\toprule
Variant & Channels ($\ell=0,1,2,3$) & TAS widths & Scalar blocks & Parameters \\
\midrule
MP-XS & 96 / 24 / 16 / 8 & -- & -- & 519\,521 \\
MP-S & 192 / 48 / 32 / 16 & -- & -- & 1\,940\,609 \\
MP-M & 384 / 96 / 64 / 32 & -- & -- & 7\,488\,449 \\
MP-L & 768 / 192 / 128 / 64 & -- & -- & 29\,406\,785 \\
TAS-XS & 96 / 24 / 16 / 8 & 3 / 4 & 48 & 591\,143 \\
TAS-S & 96 / 24 / 16 / 8 & 24 / 64 & 6 & 1\,426\,673 \\
TAS-M & 96 / 24 / 16 / 8 & 48 / 128 & 6 & 2\,099\,153 \\
TAS-L & 96 / 24 / 16 / 8 & 96 / 256 & 6 & 3\,547\,793 \\
\bottomrule
\end{tabularx}\par\medskip
\begin{tabularx}{\linewidth}{@{}l>{\raggedright\arraybackslash}X@{}}
\toprule
Shared hyperparameter & Setting \\
\midrule
Interaction layers & 3 \\
$\ell_{\max}$ & 3 \\
Radial basis & 32 \arch{PhysNet} functions \\
Message cutoff (\AA) & 4.5 \\
Edge message & $Y_{ij}^{(\ell)},\,x_j$ \\
Long-range terms in training & Untruncated \arch{SO3LR} electrostatics and dispersion \\
Electrostatic scale & 4.0 \\
Dispersion scale & 1.2 \\
Batch size & 256 structures \\
Learning rate at update $t$ & $10^{-3}\times 0.85^{t/500\,000}$ \\
Epochs & 40 \\
TAS scalar projection rank & 6 (2 for TAS-XS) \\
TAS angular projection ranks & $(12,8,4)$; $(3,2,1)$ for TAS-XS \\
\bottomrule
\end{tabularx}

\end{table}

\begin{table}[H]
    \centering\small
    \renewcommand{\arraystretch}{1.0}
    \caption{\soformer hyperparameters for the OMol-4M application benchmark. The dash for \soformer-S denotes dense angular mixing.}
    \label{tab:omol4m_application_hyperparameters}
    \begin{tabularx}{\linewidth}{@{}>{\raggedright\arraybackslash}Xccc@{}}
\toprule
Hyperparameter & \soformer-S & \soformer-M & \soformer-XL \\
\midrule
Interaction layers & 3 & 3 & 6 \\
$\ell_{\max}$ & 3 & 3 & 3 \\
Channels ($\ell=0,1,2,3$) & 48 / 12 / 12 / 8 & 96 / 24 / 16 / 8 & 128 / 64 / 64 / 64 \\
Cutoff (\AA) & 5.0 & 5.0 & 6.0 \\
Radial basis & 32 \arch{PhysNet} & 32 \arch{PhysNet} & 32 \arch{PhysNet} \\
TAS tensor-product width & 32 & 64 & 128 \\
TAS conditioning width & 128 & 128 & 1024 \\
TAS scalar input rank & 4 & 6 & 6 \\
TAS angular projection ranks & -- & 12 / 8 / 4 & 16 / 16 / 12 \\
Edge message & $Y_{ij}^{(\ell)}$ & $Y_{ij}^{(\ell)},\,x_j$ & $Y_{ij}^{(\ell)},\,x_j$ \\
ZBL short-range repulsion & Yes & Yes & No \\
Trainable parameters & 706\,810 & 2\,120\,850 & 51\,931\,768 \\
\midrule
Epochs & \multicolumn{3}{c}{80} \\
Batch size & \multicolumn{3}{c}{256 structures} \\
Learning rate schedule & \multicolumn{3}{c}{Cosine} \\
Peak learning rate & \multicolumn{3}{c}{$1.5\times10^{-3}$} \\
\bottomrule
\end{tabularx}

\end{table}

\begin{table}[H]
    \centering\small
    \renewcommand{\arraystretch}{1.0}
    \setlength{\tabcolsep}{2.8pt}
    \caption{Hyperparameters of the models trained on SPICE in this work.
    Channel counts start at $\ell=0$ and angular ranks at $\ell=1$.
    Dashes for the angular ranks of \soformer-S denote dense mixing.
    Arrows indicate changes in energy weight as described in
    Sec.~\ref{sec:si:spice}. The \soformer-LES parameter count includes
    the electrostatic head.}
    \label{tab:spice_hyperparameters}
    \begin{tabularx}{\linewidth}{@{}>{\raggedright\arraybackslash}Xccccc@{}}
\toprule
Hyperparameter & \soformer-S & \soformer-M & \soformer-L & \soformer-LES & \sokrates \\
\midrule
Interaction layers & 2 & 3 & 4 & 2 & 3 \\
$\ell_{\max}$ & 3 & 3 & 4 & 3 & 3 \\
Channels by degree & 48/12/12/8 & 96/24/16/8 & 128 each & 96/48/32/16 & 132/1/1/1 \\
Cutoff (\AA) & 5.0 & 5.0 & 5.0 & 6.0 & 5.0 \\
Geometric shift widths & 1/1/1 & 4/4/4 & 64/64/64/64 & 2/2/2 & -- \\
Edge message & $Y_{ij}^{(\ell)}$ & $Y_{ij}^{(\ell)},\,x_j$ & $Y_{ij}^{(\ell)},\,x_j$ & $Y_{ij}^{(\ell)},\,x_j$ & $Y_{ij}^{(\ell)}$ \\
TAS tensor-product width & 32 & 64 & 192 & 96 & -- \\
TAS conditioning width & 256 & 128 & 384 & 256 & -- \\
TAS scalar input rank & 4 & 6 & 6 & 6 & -- \\
TAS scalar blocks & 8 & 6 & 16 & 6 & -- \\
Angular input ranks & -- & 12/8/4 & 16/16/12/12 & 12/8/4 & -- \\
Angular output ranks & -- & 12/8/4 & 24/24/6/6 & 12/8/4 & -- \\
Trainable parameters & 721\,064 & 2\,060\,360 & 35\,264\,376 & 2\,878\,073 & 428\,879 \\
Batch size & 256 & 256 & 64 & 256 & 256 \\
Energy weight $\lambda_E$ & 0.01 & 0.01 & $0.01\to0.10$ & $0.01\to0.30$ & $0.01\to0.10$ \\
Force weight $\lambda_F$ & 0.99 & 0.99 & 0.99 & 1.00 & 0.99 \\
Epochs & 300 & 300 & 200 & 300 & 300 \\
\midrule
Radial basis & \multicolumn{5}{c}{32 \arch{PhysNet} functions} \\
Peak learning rate & \multicolumn{5}{c}{$10^{-3}$} \\
\bottomrule
\end{tabularx}

\end{table}

\begin{table}[H]
    \centering\small
    \caption{Mean absolute errors by SPICE test subset for \sokrates, \soformer-S/M/L,
    \arch{MACE-OFF23} and \arch{eSEN}. Each structure's energy error is
    normalized by atom count. Force errors are computed over Cartesian
    components. Values for \soformer-S are means across five training runs. The \soformer{} and \sokrates{} results exclude the
    13 PubChem structures identified in Sec.~\ref{sec:si:spice}. \arch{MACE-OFF23} and \arch{eSEN} values are from the
    literature; we evaluated the other models directly.
    $^\dagger$The \arch{eSEN} paper reports MAE only and does not specify whether
    the same PubChem structures were excluded. The Average column weights
    the seven subsets equally. Bold marks the lowest comparable error at
    the displayed precision; \arch{eSEN} PubChem values and averages are not ranked.}
    \label{tab:spice}
    \begin{adjustbox}{max width=\linewidth}
        \begin{tabular}{lrrrrrrrr}
\toprule
Model & PubChem & \shortstack{DES370K\\monomers} & \shortstack{DES370K\\dimers} & Dipeptides & \shortstack{Solvated\\amino acids} & Water & QMugs & Average \\
\midrule
\multicolumn{9}{l}{\textbf{Energy per atom ($\mathrm{kcal\,mol^{-1}}$)}} \\
\sokrates & 0.039 & 0.022 & 0.021 & 0.018 & 0.040 & 0.026 & 0.023 & 0.027 \\
\soformer-S & 0.032 & 0.020 & 0.015 & 0.015 & 0.056 & 0.020 & 0.019 & 0.025 \\
\soformer-M & 0.014 & 0.015 & 0.008 & 0.008 & 0.036 & 0.008 & 0.010 & 0.014 \\
\soformer-L & \textbf{0.003} & 0.005 & \textbf{0.003} & \textbf{0.001} & \textbf{0.002} & \textbf{0.003} & \textbf{0.002} & \textbf{0.003} \\
\arch{MACE-OFF23} S & 0.033 & 0.024 & 0.023 & 0.019 & 0.037 & 0.039 & 0.024 & 0.028 \\
\arch{MACE-OFF23} M & 0.021 & 0.015 & 0.013 & 0.012 & 0.028 & 0.018 & 0.016 & 0.017 \\
\arch{MACE-OFF23} L & 0.020 & 0.014 & 0.012 & 0.010 & 0.023 & 0.019 & 0.010 & 0.015 \\
\arch{eSEN}-3.2M$^\dagger$ & 0.005 & 0.004 & 0.005 & 0.002 & 0.007 & 0.006 & 0.004 & 0.005 \\
\arch{eSEN}-6.5M$^\dagger$ & 0.003 & \textbf{0.003} & \textbf{0.003} & 0.002 & 0.006 & \textbf{0.003} & 0.003 & 0.003 \\
\midrule
\multicolumn{9}{l}{\textbf{Force ($\mathrm{kcal\,mol^{-1}}\,\text{\AA}^{-1}$)}} \\
\sokrates & 0.767 & 0.342 & 0.308 & 0.506 & 0.762 & 0.506 & 0.911 & 0.586 \\
\soformer-S & 0.395 & 0.162 & 0.155 & 0.273 & 0.489 & 0.316 & 0.469 & 0.323 \\
\soformer-M & 0.183 & 0.070 & 0.074 & 0.128 & 0.249 & 0.173 & 0.225 & 0.157 \\
\soformer-L & \textbf{0.058} & \textbf{0.021} & \textbf{0.022} & \textbf{0.036} & \textbf{0.085} & 0.059 & \textbf{0.072} & \textbf{0.051} \\
\arch{MACE-OFF23} S & 0.823 & 0.407 & 0.376 & 0.578 & 0.889 & 0.658 & 0.956 & 0.670 \\
\arch{MACE-OFF23} M & 0.474 & 0.216 & 0.208 & 0.329 & 0.536 & 0.352 & 0.544 & 0.380 \\
\arch{MACE-OFF23} L & 0.340 & 0.152 & 0.153 & 0.235 & 0.448 & 0.313 & 0.390 & 0.290 \\
\arch{eSEN}-3.2M$^\dagger$ & 0.141 & 0.043 & 0.064 & 0.070 & 0.133 & 0.089 & 0.131 & 0.096 \\
\arch{eSEN}-6.5M$^\dagger$ & 0.097 & 0.029 & 0.049 & 0.046 & \textbf{0.085} & \textbf{0.058} & 0.087 & 0.064 \\
\bottomrule
\end{tabular}

    \end{adjustbox}
\end{table}

\begin{table}[H]
    \centering\small
    \caption{Root-mean-square errors by SPICE test subset. Energy errors are normalized by atom count and force errors are computed over Cartesian components. For \soformer{} and \sokrates{}, we exclude the 13 PubChem structures identified in Sec.~\ref{sec:si:spice}. Five-model averaging for \soformer-S and equal subset weights follow Table~\ref{tab:spice}. Bold marks the lowest error at the displayed precision. \arch{MACE-OFF23} values are from Kovács \textit{et al.}~\cite{Kovcs2025}. No RMSEs were reported for \arch{eSEN}.}
    \label{tab:spice-rmse}
    \begin{adjustbox}{max width=\linewidth}
        \begin{tabular}{lrrrrrrrr}
\toprule
Model & PubChem & \shortstack{DES370K\\monomers} & \shortstack{DES370K\\dimers} & Dipeptides & \shortstack{Solvated\\amino acids} & Water & QMugs & Average \\
\midrule
\multicolumn{9}{l}{\textbf{Energy per atom ($\mathrm{kcal\,mol^{-1}}$)}} \\
\sokrates & 0.096 & 0.034 & 0.037 & 0.024 & 0.050 & 0.035 & 0.030 & 0.044 \\
\soformer-S & 0.090 & 0.026 & 0.026 & 0.026 & 0.060 & 0.027 & 0.024 & 0.040 \\
\soformer-M & 0.067 & 0.017 & 0.014 & 0.013 & 0.038 & 0.012 & 0.014 & 0.025 \\
\soformer-L & \textbf{0.033} & \textbf{0.006} & \textbf{0.006} & \textbf{0.002} & \textbf{0.003} & \textbf{0.005} & \textbf{0.002} & \textbf{0.008} \\
\arch{MACE-OFF23} S & 0.063 & 0.034 & 0.035 & 0.029 & 0.046 & 0.048 & 0.030 & 0.041 \\
\arch{MACE-OFF23} M & 0.047 & 0.021 & 0.021 & 0.020 & 0.036 & 0.023 & 0.021 & 0.027 \\
\arch{MACE-OFF23} L & 0.057 & 0.019 & 0.020 & 0.016 & 0.030 & 0.023 & 0.013 & 0.026 \\
\midrule
\multicolumn{9}{l}{\textbf{Force ($\mathrm{kcal\,mol^{-1}}\,\text{\AA}^{-1}$)}} \\
\sokrates & 1.428 & 0.542 & 0.732 & 0.774 & 1.092 & 0.700 & 1.457 & 0.961 \\
\soformer-S & 0.841 & 0.259 & 0.373 & 0.419 & 0.692 & 0.439 & 0.752 & 0.539 \\
\soformer-M & 0.558 & 0.115 & 0.182 & 0.202 & 0.341 & 0.239 & 0.371 & 0.287 \\
\soformer-L & \textbf{0.457} & \textbf{0.034} & \textbf{0.073} & \textbf{0.062} & \textbf{0.118} & \textbf{0.085} & \textbf{0.126} & \textbf{0.136} \\
\arch{MACE-OFF23} S & 1.426 & 0.603 & 0.657 & 0.853 & 1.235 & 0.907 & 1.440 & 1.017 \\
\arch{MACE-OFF23} M & 0.934 & 0.330 & 0.388 & 0.513 & 0.742 & 0.493 & 0.847 & 0.607 \\
\arch{MACE-OFF23} L & 0.769 & 0.237 & 0.295 & 0.373 & 0.621 & 0.433 & 0.627 & 0.479 \\
\bottomrule
\end{tabular}

    \end{adjustbox}
\end{table}

\begin{table}[H]
    \centering\small
    \caption{Simulated water density ($\mathrm{g\,cm^{-3}}$) at 1~bar. Numbered rows identify the five independently trained \soformer-S models. Summary rows give means and sample standard deviations across these models for \soformer-S and across four 250~ps trajectory blocks for \soformer-M and \soformer-LES.}
    \label{tab:water-density}
    \begin{adjustbox}{max width=\linewidth}
        \begin{tabular}{lrrrrr}
\toprule
Model & 273.15 K & 277.15 K & 298.15 K & 313.15 K & 333.15 K \\
\midrule
\soformer-S (1) & 1.001 & 1.002 & 1.000 & 0.995 & 0.986 \\
\soformer-S (2) & 1.020 & 1.020 & 1.015 & 1.007 & 0.997 \\
\soformer-S (3) & 1.042 & 1.040 & 1.029 & 1.018 & 1.004 \\
\soformer-S (4) & 0.998 & 0.997 & 0.990 & 0.984 & 0.972 \\
\soformer-S (5) & 0.994 & 0.995 & 0.991 & 0.985 & 0.973 \\
\addlinespace
\soformer-S & $1.011\pm0.020$ & $1.011\pm0.019$ & $1.005\pm0.016$ & $0.998\pm0.015$ & $0.987\pm0.014$ \\
\soformer-M & $1.012\pm0.002$ & $1.012\pm0.002$ & $1.010\pm0.001$ & $1.004\pm0.001$ & $0.994\pm0.001$ \\
\soformer-LES & $1.060\pm0.002$ & $1.058\pm0.003$ & $1.045\pm0.001$ & $1.033\pm0.001$ & $1.019\pm0.001$ \\
\bottomrule
\end{tabular}

    \end{adjustbox}
\end{table}

\begin{table}[H]
    \centering\small
    \caption{Simulated water self-diffusion coefficients ($10^{-9}\,\mathrm{m^2\,s^{-1}}$) at 1~bar before and after the Yeh--Hummer correction~\cite{yeh2004diffusion}. Model numbering follows Table~\ref{tab:water-density}. For \soformer-S, summary rows give the mean and sample standard deviation across five models. For \soformer-M, they give the estimate from the full 1~ns analysis window and the sample standard deviation across four 250~ps blocks.}
    \label{tab:water-diffusion}
    \begin{adjustbox}{max width=\linewidth}
        \begin{tabular}{lrrrrr}
\toprule
Model & 273.15 K & 277.15 K & 298.15 K & 313.15 K & 333.15 K \\
\midrule
\multicolumn{6}{l}{\textbf{Periodic cell}} \\
\soformer-S (1) & 0.797 & 0.954 & 1.818 & 2.700 & 4.060 \\
\soformer-S (2) & 1.421 & 1.616 & 2.684 & 3.595 & 4.920 \\
\soformer-S (3) & 1.602 & 1.838 & 3.040 & 3.801 & 5.188 \\
\soformer-S (4) & 1.226 & 1.428 & 2.451 & 3.409 & 4.884 \\
\soformer-S (5) & 1.171 & 1.349 & 2.499 & 3.309 & 4.908 \\
\addlinespace
\soformer-S & $1.243\pm0.302$ & $1.437\pm0.330$ & $2.498\pm0.445$ & $3.363\pm0.415$ & $4.792\pm0.427$ \\
\soformer-M & $1.059\pm0.061$ & $1.244\pm0.121$ & $2.277\pm0.096$ & $3.020\pm0.059$ & $4.460\pm0.237$ \\
\midrule
\multicolumn{6}{l}{\textbf{Yeh--Hummer corrected}} \\
\soformer-S (1) & 0.936 & 1.115 & 2.124 & 3.137 & 4.710 \\
\soformer-S (2) & 1.561 & 1.778 & 2.991 & 4.034 & 5.571 \\
\soformer-S (3) & 1.743 & 2.002 & 3.348 & 4.241 & 5.841 \\
\soformer-S (4) & 1.365 & 1.589 & 2.756 & 3.845 & 5.530 \\
\soformer-S (5) & 1.310 & 1.510 & 2.804 & 3.745 & 5.554 \\
\addlinespace
\soformer-S & $1.383\pm0.303$ & $1.599\pm0.330$ & $2.804\pm0.446$ & $3.800\pm0.416$ & $5.441\pm0.428$ \\
\soformer-M & $1.199\pm0.061$ & $1.406\pm0.121$ & $2.584\pm0.096$ & $3.458\pm0.059$ & $5.111\pm0.237$ \\
\bottomrule
\end{tabular}

    \end{adjustbox}
\end{table}

\begin{table}[H]
    \centering\footnotesize
    \setlength{\tabcolsep}{4pt}
    \renewcommand{\arraystretch}{0.92}
    \caption{Liquid densities and molar enthalpies of vaporization at 298.15~K. Model columns give predictions from \soformer-LES (\arch{SO3F}) and \arch{MACELES-OFF} (\arch{MACE}). Experimental and \arch{MACELES-OFF} values are from Kim \textit{et al.}~\cite{kim2025les}. The final rows give the mean absolute error, root-mean-square error and coefficient of determination across the 39 liquids relative to experiment.}
    \label{tab:liquid_densities}\label{tab:densities}
    \begin{tabular}{l rrr rrr}
        \toprule
        & \multicolumn{3}{c}{Density ($\mathrm{g\,cm^{-3}}$)}
        & \multicolumn{3}{c}{$\Delta H_{\mathrm{vap}}$ ($\mathrm{kcal\,mol^{-1}}$)} \\
        \cmidrule(lr){2-4}\cmidrule(lr){5-7}
        Compound & Exp. & \arch{SO3F} & \arch{MACE} & Exp. & \arch{SO3F} & \arch{MACE} \\
        \midrule
        1,2,4-trimethylbenzene & 0.8720 & 0.9053 & 0.9329 & 11.37 & 9.89 & 10.71 \\
1,2-dimethylbenzene & 0.8760 & 0.9187 & 0.9284 & 10.38 & 9.26 & 9.34 \\
1,4-dichlorobutane & 1.1600 & 1.1127 & 1.0841 & 11.09 & 8.10 & 13.47 \\
1-butanamine & 0.7370 & 0.7636 & 0.7785 & 8.54 & 7.93 & 10.34 \\
1-butanol & 0.8060 & 0.8385 & 0.8226 & 12.51 & 11.51 & 12.55 \\
Isopropylbenzene & 0.8570 & 0.9125 & 0.9038 & 10.79 & 9.59 & 9.32 \\
1-octanol & 0.8220 & 0.8481 & 0.8375 & 16.73 & 15.30 & 15.02 \\
1-pentanol & 0.8120 & 0.8424 & 0.8183 & 13.63 & 12.66 & 15.95 \\
1-propanamine & 0.7110 & 0.7463 & 0.7519 & 7.40 & 7.21 & 10.51 \\
2,4-dimethyl-3-pentanone & 0.8000 & 0.8114 & 0.7878 & 10.03 & 7.98 & 9.45 \\
2-hexanone & 0.8070 & 0.8230 & 0.8060 & 10.23 & 8.60 & 9.56 \\
2-methyl-2-butanol & 0.8050 & 0.8167 & 0.8008 & 11.16 & 10.49 & 12.56 \\
2-methylphenol & 1.0330 & 1.0779 & 1.1207 & 13.88 & 12.99 & 17.22 \\
2-methylpropan-2-ol & 0.7580 & 0.7950 & 0.7578 & 11.16 & 9.74 & 11.49 \\
3-methylpyridine & 0.9530 & 1.0241 & 1.0106 & 10.27 & 10.07 & 11.23 \\
4-methylphenol & 1.0180 & 1.0642 & 1.1035 & 14.39 & 13.61 & 16.24 \\
acetophenone & 1.0300 & 1.0803 & 1.0687 & 12.45 & 12.49 & 12.60 \\
aniline & 1.0170 & 1.0595 & 1.0872 & 12.54 & 12.72 & 13.45 \\
benzaldehyde & 1.0440 & 1.0938 & 1.0720 & 11.23 & 11.15 & 13.62 \\
Benzenethiol & 1.0780 & 1.1048 & 1.0940 & 11.47 & 10.16 & 11.85 \\
benzyl alcohol & 1.0440 & 1.0953 & 1.1175 & 15.06 & 15.03 & 16.41 \\
cyclohexanamine & 0.8630 & 0.9259 & 0.9310 & 10.23 & 9.27 & 11.17 \\
cyclopentanone & 0.9450 & 0.9629 & 0.9765 & 10.18 & 8.64 & 10.35 \\
diethyl sulfide & 0.8460 & 0.8361 & 0.7967 & 8.58 & 6.99 & 8.73 \\
diisopropyl ether & 0.7250 & 0.7150 & 0.7069 & 7.71 & 5.94 & 7.35 \\
dimethylacetamide & 0.9370 & 0.9697 & 0.9721 & 11.99 & 10.87 & 13.49 \\
Dimethyl sulfoxide & 1.0960 & 1.1406 & 1.0790 & 12.63 & 12.22 & 13.55 \\
methanol & 0.7870 & 0.8197 & 0.7727 & 8.95 & 8.90 & 6.39 \\
methylbenzoate & 1.0840 & 1.1389 & 1.1259 & 13.28 & 12.36 & 10.62 \\
morpholine & 0.9960 & 1.0404 & 1.0568 & 10.83 & 9.78 & 11.90 \\
N,N-dimethylaniline & 0.9530 & 0.9957 & 1.0239 & 11.91 & 11.93 & 11.91 \\
n-butanethiol & 0.8370 & 0.8481 & 0.8126 & 8.88 & 7.41 & 6.84 \\
N-ethyl-ethanamine & 0.7020 & 0.7139 & 0.8008 & 7.45 & 6.80 & 8.58 \\
N-methylacetamide & 0.8940 & 0.9949 & 0.9738 & 13.30 & 13.86 & 15.70 \\
o-chloroaniline & 1.2100 & 1.2546 & 1.2079 & 13.91 & 12.24 & 15.37 \\
phenol & 1.0540 & 1.1235 & 1.1445 & 14.05 & 13.22 & 16.61 \\
pyridine & 0.9780 & 1.0227 & 0.9869 & 9.61 & 9.10 & 6.63 \\
quinoline & 1.0900 & 1.1474 & 1.1584 & 11.34 & 13.00 & 10.69 \\
styrene & 0.9010 & 0.9607 & 0.9342 & 10.13 & 10.05 & 10.48 \\
\midrule
MAE & -- & 0.0395 & 0.0422 & -- & 0.953 & 1.351 \\
RMSE & -- & 0.0440 & 0.0509 & -- & 1.160 & 1.645 \\
$R^2$ & -- & 0.8861 & 0.8479 & -- & 0.701 & 0.399 \\
        \bottomrule
    \end{tabular}
\end{table}

\clearpage

\end{document}